\documentclass[reprint, amsmath, amssymb, aps, prl, superscriptaddress]{revtex4-2}

\usepackage{graphicx}
\usepackage{xcolor}
\usepackage{dcolumn}
\usepackage{bm}

\usepackage{bbold}
\usepackage{enumitem}
\usepackage{titlesec}
\usepackage{mathtools}
\usepackage{changes}
\usepackage{orcidlink}
\usepackage{float}

\usepackage{changes}

\hypersetup{colorlinks = true, urlcolor = blue, linkcolor = blue, citecolor = blue}

\newcommand{\MPI}
{\affiliation{Max-Planck-Institut für Festkörperforschung, Heisenbergstraße 1, 70569 Stuttgart, Germany}}
\newcommand{\Trieste}
{\affiliation{Dipartimento di Fisica, Università di Trieste, Strada Costiera 11, I-34151 Trieste, Italy}}
\newcommand{\CCQ}
{\affiliation{Center for Computational Quantum Physics, Flatiron Institute, New York 10010, USA}}
\newcommand{\KC}
{\affiliation{Theory and Simulation of Condensed Matter, Department of Physics,
King’s College London, The Strand, London WC2R 2LS, United Kingdom}}
\newcommand{\UH}
{\affiliation{I. Institute of Theoretical Physics, University of Hamburg, 20355 Hamburg, Germany}}
\newcommand{\EP}
{\affiliation{CPHT, CNRS, École Polytechnique, Institut Polytechnique de Paris, 91120 Palaiseau, France}}
\newcommand{\CDF}
{\affiliation{Collège de France, Université PSL, 11 place Marcelin Berthelot, 75005 Paris, France}}
\newcommand{\UG}
{\affiliation{Department of Quantum Matter Physics,
Université de Genève, Genève CH-1211, Suisse}}
\newcommand{\Saclay}
{\affiliation{Université Paris-Saclay, CNRS, CEA, Institut de Physique Théorique, 91191, Gif-sur-Yvette, France}}
\newcommand{\MPCDF}
{\affiliation{Max Planck Computing and Data Facility, Gießenbachstraße 2, 85748 Garching b. München, Germany}}
\newcommand{\US}
{\affiliation{Institut f\"ur Funktionelle Materie und Quantentechnologien, Universit\"at Stuttgart, 70550 Stuttgart, Germany}}
\newcommand{\TUG}
{\affiliation{Institute of Theoretical and Computational Physics, Graz University of Technology, NAWI Graz, 8010 Graz, Austria}}

\newcommand{\eq}{\!=\!}
\newcommand{\pdag}{\phantom{\dagger}}
\newcommand{\up}{\uparrow}
\newcommand{\dn}{\downarrow}

\usepackage[normalem]{ulem}

\begin{document}
\title{Only Time Can Tell: Zero-Frequency vs. Equal-Time Magnetic Correlations 
in the Triangular Lattice Fermi-Hubbard model and Cold Atoms Simulators
}

\author{M.~O.~Malcolms\orcidlink{0000-0002-5502-8583}}
\thanks{Both authors contributed equally.}
\MPI
\author{Dominik Kiese\orcidlink{0000-0002-9263-8022}}
\thanks{Both authors contributed equally.}
\CCQ
\author{Henri Menke\orcidlink{0000-0001-5245-5400}}
\MPI
\MPCDF
\author{Nils Wentzell\orcidlink{0000-0003-3613-007X}}
\CCQ
\author{Julian Stobbe\orcidlink{0000-0002-5228-7993}}
\UH
\author{Maria Daghofer\orcidlink{0000-0001-9434-8937}}
\US
\author{Olivier Parcollet\orcidlink{0000-0002-0389-2660}}
\CCQ
\Saclay
\author{Georg Rohringer\orcidlink{0000-0002-4499-6693}}
\KC
\UH
\author{Michel Ferrero\orcidlink{0000-0003-1882-2881}}
\EP
\CDF
\author{Antoine Georges\orcidlink{0000-0001-9479-9682}}
\CDF
\CCQ
\EP
\UG
\author{Thomas Sch\"afer\orcidlink{0000-0002-1105-5619}}
\email{thomas.schaefer@tugraz.at}
\TUG
\MPI
\Trieste

\date{\today}

\begin{abstract}
    Ultracold atoms in optical lattices offer a controlled platform to simulate quantum many-body systems. Recent experiments have investigated the interplay of geometric frustration and itinerant magnetism in triangular Fermi-Hubbard models, uncovering ferromagnetic correlations driven by particle doping, even under conditions deviating from the Nagaoka limit. In this work, we study the doped triangular lattice Hubbard model using a suite of advanced numerical methods, including (cluster) dynamical mean-field theory, the dynamical vertex approximation, and numerically exact diagrammatic Monte Carlo simulations. We compute the evolution of real-space spin correlations upon particle doping, demonstrating the onset of nearest-neighbor ferromagnetic correlations and showing quantitative agreement with the experiment. Further, we point out that the physics revealed by the actual zero-frequency response can differ substantially from an analysis based on equal-time correlations. This motivates further experiments on ultracold atoms with two-photon spin-sensitive Bragg spectroscopy to determine the nature of magnetic ordering tendencies.
\end{abstract}

\maketitle

\emph{Introduction.} Analog quantum simulators, such as ultracold atoms trapped in optical lattices, provide a unique opportunity to study  quantum many-body systems under highly controlled conditions~\cite{Gross2017, Schaefer2020}. By employing multiple counterpropagating laser beams to generate a standing wave pattern, a wide array of lattice geometries with variable potential depths can be constructed. External magnetic fields can be used to tune the interactions between individual atoms. Quantum gas microscopes have further advanced fluorescent imaging to a resolution that can discern individual atoms, thereby providing snapshots of atomic density distributions \cite{Gross2021,Bakr2009,Sherson2010,Cheuk2015,Parson2015}.

The periodic potential generated by interfering laser beams gives rise to a series of Bloch bands. It is possible to fill only the lowest band by pre-cooling the atoms in a harmonic trap and then loading them adiabatically into the lattice. In the context of a binary mixture of fermionic atoms, such as Lithium-6 in its two lowest hyperfine states, this configuration provides a pristine realization of the doped Fermi-Hubbard model~\cite{Esslinger2010, Schaefer2020}. Here, the ratio between the tunneling amplitude $t$ and the interaction $U$ of two atoms residing at the same site can be controlled via the depth of the laser potential and an external magnetic field varied around the Lithium-6 Feshbach resonance. Using this protocol, several properties of the repulsive Hubbard model could be probed, such as the appearance of Mott-insulating phases~\cite{Joerdens2008, Schneider2008}, its equation of state~\cite{Cocchi2016}, as well as spin and charge correlations~\cite{Hart2015, Mazurenko2017, Drewes2016, Drewes2017, Maxwell2016, Cheuk2016, Brown2017}.

\begin{figure}[t!]
    \centering
    \includegraphics[width=\linewidth]{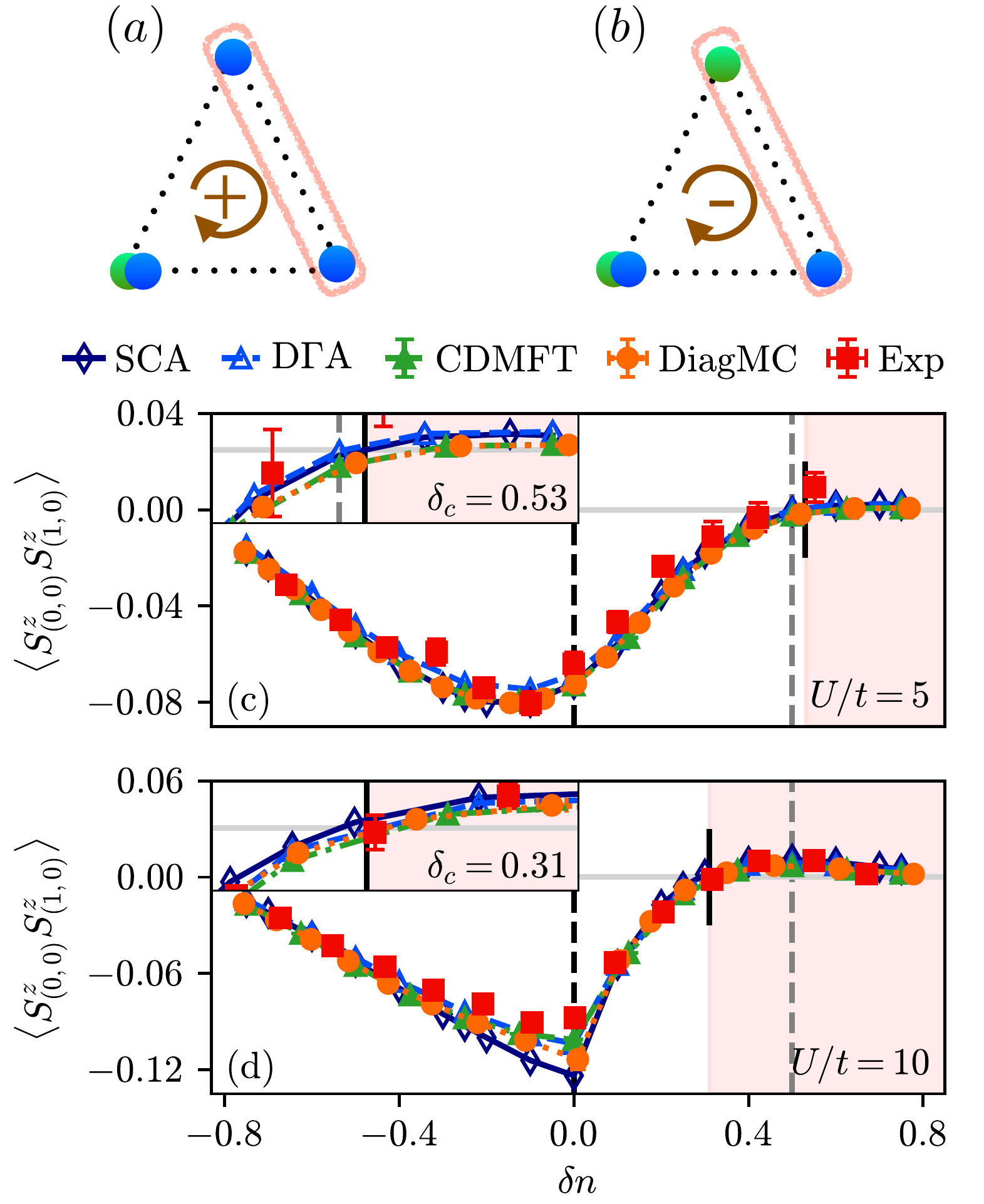}
    \caption{(a,b): Doublon motion on a triangular plaquette couples to the exchange symmetry of the two background spins. Triplet (a) and singlet (b) configurations produce different signs for cyclic hopping, favoring the triplet sector kinetically in the strong-coupling limit \cite{Supplemental}. (c),~(d): Nearest-neighbor equal-time spin-spin correlation function for the doped triangular lattice Hubbard model. Numerical results are obtained at $T/t \eq 0.5$. The experimental data of Ref.~\cite{Lebrat2024} were taken at (c) $U/t \eq 5.32(21)$, $T/t \eq 0.74(13)$ and (d) $U/t \eq 9.86(28), T/t \eq 0.62(4)$. The dashed grey vertical line shows the van Hove filling, the black one half-filling. The shaded regions indicate $\delta n\!>\!\delta_c$, whose beginning is also marked by a vertical solid black line.}
    \label{fig:figure1}
\end{figure}

In recent experiments~\cite{Xu2023, Prichard2023, Lebrat2024}, the interplay between geometric frustration and doping-induced magnetism in triangular Fermi-Hubbard models has been examined. While the half-filled model at large enough $U$ exhibits antiferromagnetic correlations characteristic of 120$^\circ$ spin order~\cite{Szasz2020,Wietek2021}, particle doping promotes ferromagnetic correlations around individual doublons. A minimal picture of this kinetic mechanism is provided by a doublon moving on a triangular plaquette [Fig.~\ref{fig:figure1}(a,b)]. As the doublon traverses the plaquette, it permutes the spins on the singly occupied sites, coupling its motion to their spin state. The symmetric triplet and antisymmetric singlet sectors therefore impose different signs on the doublon’s cyclic motion. For $t\!>\!0$ considered here, the triplet sector permits a larger kinetic-energy gain for large enough $U$ \cite{Lebrat2024}, which illustrates how doublon delocalization can favor a locally ferromagnetic environment \cite{Supplemental}.

Although this situation brings to mind Nagaoka's analytic work from 1966~\cite{Nagaoka1966}, the conditions under which the experiments are conducted do not fully align with the initial hypothesis formulated therein, i.e.~measurements are taken at finite temperatures, doping levels, and interaction strengths.
Consequently, frustrated kinetic magnetism has been the focus of several theoretical works. Numerical simulations of the doped triangular lattice Hubbard model~\cite{Dieplinger2026, He2026, Li2014, Morera2022, Samajdar2024, Schloemer2024} have indeed confirmed the emergence of ferromagnetic correlations in the electron-doped regime. Nevertheless, a definitive explanation for the mechanism underlying kinetic ferromagnetism at finite doublon concentrations remains to be elucidated.

Another complication possibly hindering the unambiguous characterization of spin correlations is that
quantum gas microscopy probes the equal-time spin structure factor $S(\mathbf{q})\!\coloneq\!S(\mathbf{q},\tau\!=\!0)$, rather than the 
zero-frequency spin susceptibility $\chi(\mathbf{q},i\Omega\!=\!0)$, which is the true thermodynamic response. The precise definitions of both quantities are given in the Supplemental Material~\cite{Supplemental}. $\chi(\mathbf{q},i\Omega\!=\!0)$ detects tendencies towards long-range order in thermal equilibrium, due to its primary sensitivity to the system's long-time behavior, hence we also refer to it as ``static'' susceptibility here. In general, these two measures of correlations do not have to agree and, hence, may exhibit, for instance, distinct maxima, indicating differing dominant fluctuations.

In this Letter, we first present a multi-method, multi-messenger \cite{LeBlanc2015,Schaefer2021,Wietek2021} perspective on the doped triangular lattice Hubbard model within the temperature, doping, and interaction regime relevant (but not limited to) the experiments by Lebrat et al.~\cite{Lebrat2024}. We utilize the complementary strengths of (cellular) dynamical mean-field theory [(C)DMFT]
as well as the dynamical vertex approximation (D$\Gamma$A) and numerically exact diagrammatic Monte Carlo (DiagMC) simulations in the thermodynamic limit, as well as a simple 
and computationally inexpensive strong-coupling approximation (SCA), to demonstrate the appearance of nearest-neighbor ferromagnetic correlations upon electron-doping.

After establishing a qualitative and quantitative handshake with experiment in real-space, we turn to the analysis and comparison of the (equal-time) spin structure factor and the (zero-frequency) spin susceptibility in momentum space, particularly highlighting their differences. We conclude with energetic considerations and crucial implications for the interpretation of cold atoms experiments.

\emph{Model and Methods.} We consider the Fermi-Hubbard model \cite{Hubbard1963,Qin2022,Arovas2022} on an isotropic triangular lattice
\begin{equation}
    H \eq -t \sum_{\langle ij \rangle \sigma} c^{\dagger}_{i \sigma}  c^{\pdag}_{j \sigma} + U \sum_i n_{i \up} n_{i \dn} - \mu \sum_{i} n_i,
\label{eq:Hubbard}
\end{equation}
with nearest-neighbor hopping $t\!>\!0$ and repulsive on-site interaction $U\!>\!0$. The chemical potential $\mu$ controls the electron density $n_i \eq n_{i \up} + n_{i \dn}$ per site $i$. 

For an initial assessment of the model, we perform single-site dynamical mean-field theory (DMFT) calculations of the normal state~\cite{Georges1996}. DMFT amounts to a local approximation of the self-energy computed via an auxiliary Anderson impurity model, which we solve using continuous-time quantum Monte Carlo in its interaction expansion (CT-INT \cite{Rubtsov2005,Gull2008}). For large values of $U$, lattice susceptibilities in DMFT can be calculated approximately using $3$-point impurity correlators. This approach, which we call the strong coupling approximation (SCA), is detailed in the Supplemental Material \cite{Supplemental}. 
In order to treat non-local correlations beyond DMFT, we pursue two different routes. On the one hand, we enlarge the impurity to a rotationally symmetric $7$-site cluster, i.e.,~a central site surrounded by six triangular plaquettes, and perform cellular DMFT (CDMFT) simulations~\cite{Kotliar2001, Maier2005}. On the other hand, we use the $4$-point vertex of the impurity site in DMFT to perform ladder dynamical vertex approximation (D$\Gamma$A) calculations~\cite{Toschi2007, Katanin2009, Rohringer2018} with a $\lambda$- correction {\it \`a la Moriya} in the spin channel to restore the Mermin-Wagner theorem~\cite{Mermin1966} on the lattice. 

\begin{figure*}[t!]
    \includegraphics[width=0.95\textwidth]{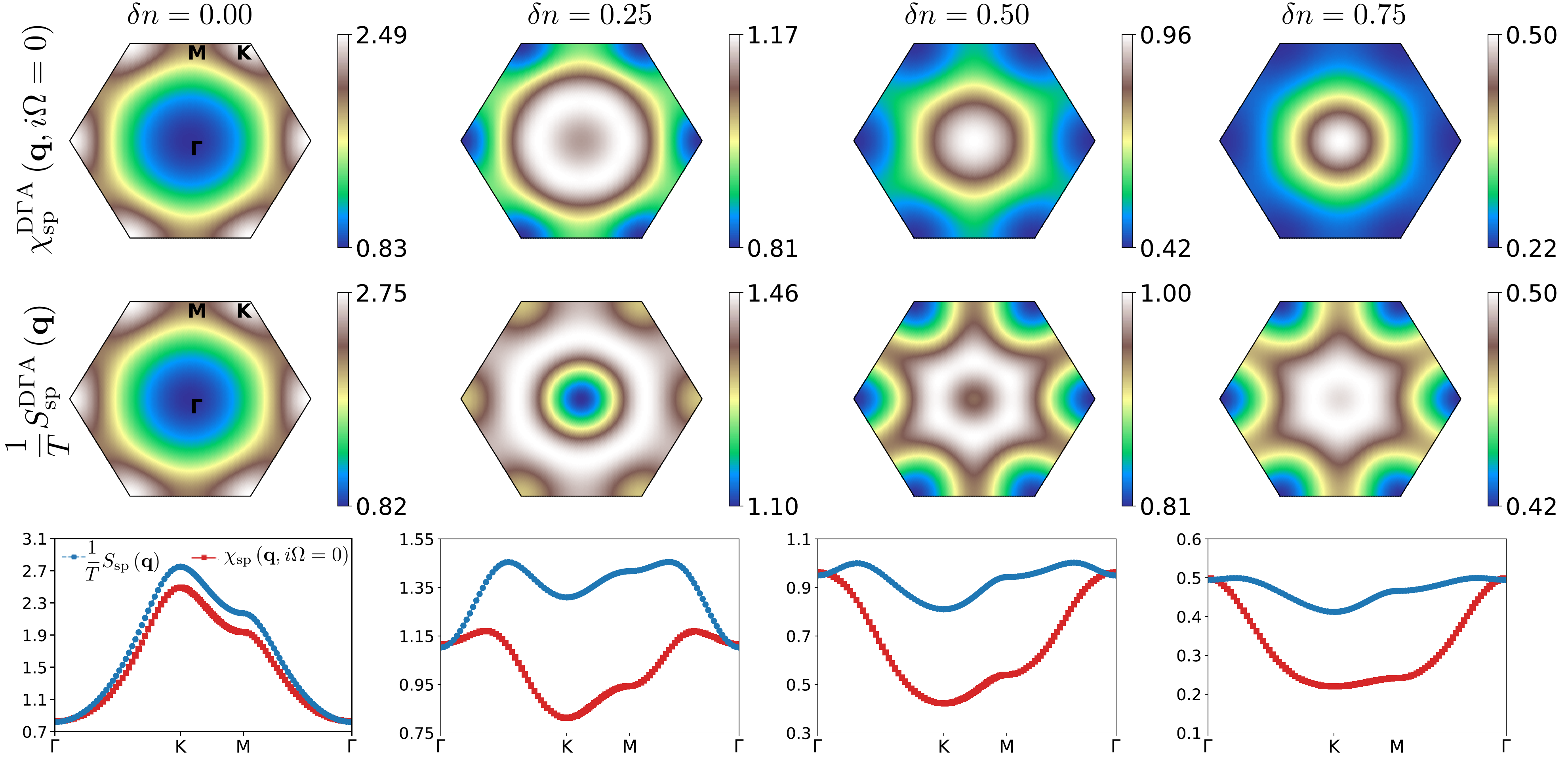}
    \caption{Electron-doping evolution of the $\mathbf{q}$-resolved D$\Gamma$A static (upper row) spin susceptibility $\chi(\mathbf{q},i\Omega=0)$ and equal-time (middle row) spin structure factor $S(\mathbf{q})$ over the Brillouin zone (BZ) and along the $\Gamma KM\Gamma$ high-symmetry path of the BZ (lower row) for $U/t\!=\!10.0$ and $T/t\!=\!0.5$. The high-symmetry points are $\mathbf{\Gamma}\!=\!\left(0,0\right)$, $\mathbf{M}\!=\!\left(0,2\pi/3\right)$ and $\mathbf{K}\!=\!\left(2\pi/3, 2\pi/\sqrt{3}\right)$. Note that the two response functions can peak at quite different momenta.
    } 
    \label{fig:static_chi_sp_BZ}
\end{figure*}

Lastly, we obtain numerically exact correlation functions in the thermodynamic limit from diagrammatic Monte Carlo (DiagMC) simulations in some parameter regimes \cite{Prokofev1998,Ferrero2023}. We use a state-of-the-art connected determinant algorithm~\cite{Rossi2017} with many-configuration Markov chain Monte Carlo sampling~\cite{Simkovic2021}. The resummation of the perturbative series calculated via DiagMC is performed using Pad\'e approximants. All methods were implemented using the TRIQS library~\cite{triqs} and TPRF~\cite{tprf}, and we further elaborate on them in the Supplemental Material~\cite{Supplemental}.

\emph{Nearest-neighbor spin correlations.} We begin our analysis of the doped triangular lattice Hubbard model by connecting to the experiments by Lebrat and coworkers. The experimental data for the nearest-neighbor equal-time spin-spin correlation function in real-space, $\left\langle S^z_{(0, 0)} S^z_{(1, 0)} \right\rangle \coloneq \left\langle S^z_{(0, 0)}(\tau) S^z_{(1, 0)} (\tau)\right\rangle$, kindly provided by the authors of Ref.~\cite{Lebrat2024}, is compared to results obtained via SCA, D$\Gamma$A, CDMFT, and DiagMC in Fig.~\ref{fig:figure1}(c,d). We fix the temperature to be $T/t\!\eq\!0.5$, which coincides with the temperature estimates for the experiment within error bars, and vary the doping $\delta n \eq \langle n_i \rangle - 1$ and interaction $U/t \eq 5, 10$. 

The data show remarkable quantitative agreement both among the different numerical methods and with the experiment. Most importantly, there exists a doping threshold $\delta_c\!>\!0$ 
(marked by a vertical black line and the onset of the pink-shaded region), where the nearest-neighbor correlations change their sign from negative (antiferromagnetic) to positive (ferromagnetic).  This indicates that particle dopants tend to polarize their local magnetic environment. In Ref.~\cite{Lebrat2024}, this type of behavior has been associated with the formation of ferromagnetic bubbles (Nagaoka polarons) around individual doublons. The value of $\delta_c$, as indicated in the insets of Fig.~\ref{fig:figure1}, decreases with increasing $U$, in agreement with previous findings~\cite{Lebrat2024}. On the hole-doped side ($\delta n < 0$), a sign change of $\left\langle S^z_{(0, 0)} S^z_{(1, 0)} \right\rangle$ is absent and antiferromagnetic correlations persist, though their magnitude is reduced. Heuristically, this can be understood by replacing the doubly occupied site with an empty site, noting that the two hopping paths shown will now interfere destructively due to an effective negative hopping amplitude for the hole [Fig.~\ref{fig:figure1}(a,b)]. This \emph{kinetic frustration} is, however, released in an antiferromagnetic background, where different hopping paths lead to distinguishable spin configurations. Hole-doping, thus, promotes weak metallic antiferromagnetism~\cite{Haerter2005}. This effect, namely that opposite signs of $\delta$ lead to different kinds of correlations, obviously arises only in the absence of particle-hole symmetry. 

We note in passing that the SCA method, though intended to be used only in the strong coupling regime, is in reasonable agreement with D$\Gamma$A and diagrammatic Monte Carlo even for $U/t \eq 5$. This is likely due to the relatively high temperatures considered, at which the behavior is rather close to the atomic (zero-hopping) limit. We substantiate this claim with an investigation of the spin correlation length $\xi_\text{sp}$ in End Matter \ref{sec:xi}, showing that, at $T/t=0.5$ and $U/t=10$, $\xi_\text{sp}$ never exceeds half a lattice spacing.

\textit{Static spin susceptibility $\chi$.} Nagaoka’s
original theorem \cite{Nagaoka1966} predicts a fully-polarized ground state emerging from infinitesimal particle doping at infinitely large $U$ and on a bipartite lattice. In order to address the triangular lattice at finite values of $U$, we probe signatures of the polaronic correlations observed in experiment beyond nearest-neighbor spin-spin correlations by studying the \textit{static} spin  susceptibility $\chi^\text{D$\Gamma$A}_\text{sp}(\mathbf{q}, i\Omega \eq 0)$ in momentum space upon particle doping using D$\Gamma$A. This technique works directly in momentum space and is, hence, best suited for such an analysis.

Our results for $U/t\!\eq\!10$ and $T/t\!\eq\!0.5$ are summarized as color maps in the upper row of Fig.~\ref{fig:static_chi_sp_BZ}, and as high-symmetry paths in its lower row (indicated by red squares). At half-filling ($\delta n\!=\!0$), the maximum of $\chi$ occurs at $\mathbf{q}\!=\!\mathbf{K}$, signaling dominant commensurate $120^{\circ}$ spin spiral correlations. As we dope with electrons, the magnitude of the maximum of $\chi$ is reduced, and a ring-shaped structure around $\mathbf{q}\!=\!\mathbf{\Gamma}$  develops, which indicates dominant incommensurate fluctuations. Between ($\delta n\!=\!0.25$) and the van Hove filling ($\delta n\!=\!0.5$) the maximum of $\chi(\mathbf{q},i\Omega\!=\!0)$ is then attained exactly at the $\mathbf{\Gamma}$-point, where it persists also for even higher doping levels. These results demonstrate predominant ferromagnetic zero-frequency fluctuations in the high particle-doping regime. As one can infer from the broadness of the peak of the susceptibility around $\mathbf{\Gamma}$, these fluctuations are rather short-ranged. This explains the quantitative agreement between our D$\Gamma$A and CDMFT results, since the 7-site cluster used for the latter seems to account for all correlations relevant in this parameter regime (see also End Matter for the quantitative extraction of the magnetic correlation length $\xi$).

\begin{figure*}[t!]
    \includegraphics[width=0.95\textwidth]{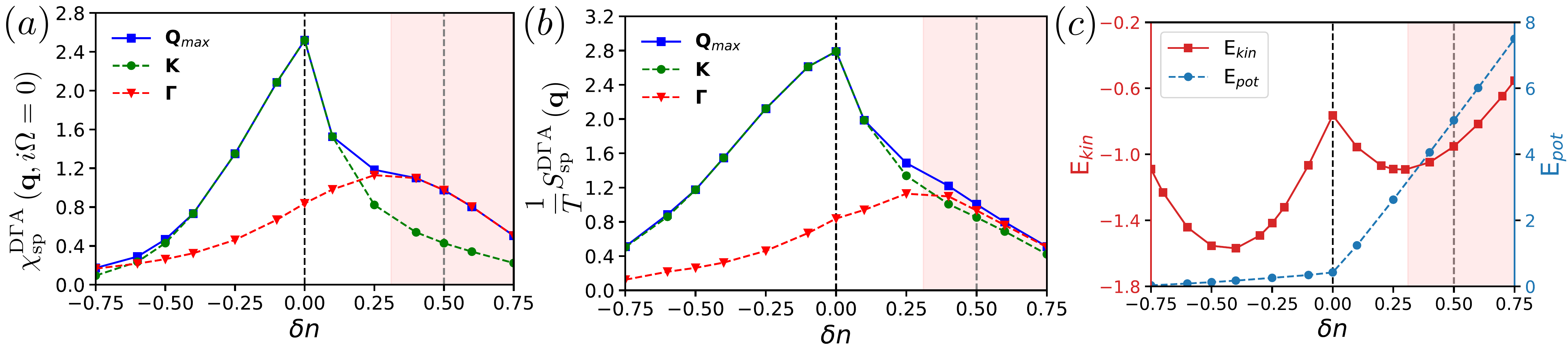}
    \caption{Results from D$\Gamma$A for $U/t\!=\!10$ and $T/t\!=\!0.5$ upon doping $\delta n$. The dashed grey vertical line shows the van Hove filling, the black one half-filling, the shaded region indicates $\delta n\!>\!\delta_c$ from Fig.~\ref{fig:figure1}. (a) Static spin susceptibility $\chi_\text{sp}(\mathbf{q},i\Omega=0)$ for three pertinent wave vectors: $\mathbf{q}=\mathbf{Q}$ (for which the maximum is attained, blue squares), $\mathbf{q}=\mathbf{K}$ (120$^\circ$ spin spiral pattern, green circles), and $\mathbf{q}=\mathbf{\Gamma}$ (ferromagnetic modulation, red triangles). (b) Analogous plot to (a), but for the equal-time spin structure factor $S(\mathbf{q})$. (c) Kinetic (red squares) and potential (blue circles) energies.
    } 
    \label{fig:fig3}
\end{figure*}

The increasing dominance of ferromagnetic correlations in the susceptibility can be further illustrated in Fig.~\ref{fig:fig3}(a). Here, the evolution of $\chi(\mathbf{q},i\Omega\!=\!0)$ with doping is plotted for three characteristic momenta: the wave vector $\mathbf{q}\!=\!\mathbf{Q}$, where $\chi(\mathbf{q},i\Omega=0)$ assumes its maximum, as well as its values at $\mathbf{q}\!=\!\mathbf{K}$ and $\mathbf{q}\!=\!\mathbf{\Gamma}$. We see that for hole doping, the maximum is always attained for commensurate $120^{\circ}$ spin spiral correlations. By increasing the filling, we can estimate the overtake of ferromagnetic fluctuations within $\delta n \in \left]0.25, 0.40\right]$. These findings are consistent with previous DMRG calculations for the ground state of the doped triangular lattice Hubbard model~\cite{Morera2022}, which likewise predict a regime of incommensurate spin-spin correlations sandwiched between $120^{\circ}$ spin spiral order near half-filling and a fully polarized state centered around $\delta\!=\!0.5$.

\textit{Equal-time spin structure factor $S$ and  comparison to $\chi$.} As already pointed out in the introduction, quantum gas microscopy is probing snapshots of spin configurations. Hence, within this technique, equal-time correlation functions are immediately accessible, and their calculation is, therefore, highly relevant to the interpretation of these experiments. As in D$\Gamma$A the spin susceptibility $\chi(\mathbf{q},i\Omega)$ is computable for all frequencies $i\Omega$, we can obtain the corresponding equal-time spin structure factor by a bosonic frequency sum:
\begin{equation}
S_\text{sp}(\mathbf{q})\!\equiv\!\chi_\text{sp}(\mathbf{q},\tau=0)\!=\! T\sum_{\Omega}\chi_\text{sp}(\mathbf{q},i\Omega).
\end{equation}
Therefore, it is instructive to compare $\frac{1}{T}S$ to $\chi$, see center and bottom rows of Fig.~\ref{fig:static_chi_sp_BZ} \footnote{We note here in passing that, due to the conservation of the total spin in the Hubbard model of Eq.~(\ref{eq:Hubbard}), $\frac{1}{T}S(\mathbf{q}=\mathbf{\Gamma})\equiv \chi_\text{sp}(\mathbf{q}=\mathbf{\Gamma},i\Omega=0)$. As stated, this equivalence hold strictly for the $\mathbf{\Gamma}$ point, and, therefore, within numerical error bars, also in our calculations. A demonstration is given in the Supplemental Material \cite{Supplemental}.}. We first turn to the momentum dependence of $S(\mathbf{q})$ on doping by inspecting the color maps in the center row: Starting at half-filling, the peak structure of $S(\mathbf{q})$ at the $\mathbf{K}$-point is continuously morphing into a ring-like (incommensurate) shape. This is quantitatively similar to the behavior of the static susceptibility considered previously, although quantitative differences already appear (see also the high-symmetry cut shown in the bottom row). However, at very large electron dopings, where the zero-frequency $\chi$ already exhibits dominant ferromagnetic fluctuations, the equal-time spin structure factor is still slightly dominated by incommensurate spin correlations, and may exhibit ferromagnetic ones only at even larger doping values. This behavior, again, can be illustrated by investigating $S(\mathbf{q})$ upon doping for the representative wave vectors $\mathbf{Q}$ (where it assumes its maximum), $\mathbf{K}$, and $\mathbf{\Gamma}$ in Fig.~\ref{fig:fig3}(b). We see that, although the value of $S(\mathbf{\Gamma})$ is very close to $S(\mathbf{Q})$, the actual maximum is always slightly off the ferromagnetic wave vector.

Let us close our comparison of $\chi$ and $S$ with three important conclusions: 
\begin{enumerate}
    \item[(i)] Although the (real-space) equal-time {\it nearest-neighbor} correlator indicates ferromagnetic correlations from a critical doping of $\delta_c\!=\!0.31$ on [Fig.~\ref{fig:figure1}(d)], the (momentum space) equal-time spin structure factor, considering all real-space distances, displays dominant incommensurate correlations for all calculated dopings  instead [Figs.~\ref{fig:static_chi_sp_BZ}
    and \ref{fig:fig3}(b)].
    \item[(ii)] The doping regime, where the thermodynamically relevant (long-time) zero-frequency spin susceptibility exhibits predominantly ferromagnetic correlations, differs dramatically from the one which is indicated by the equal-time momentum-dependent spin structure factor [Fig.~\ref{fig:fig3}(a,c)]. 
    \item[(iii)] For the considered temperature, equal-time nearest-neighbor correlations as 
    reported in the experiments do provide 
    a reasonable proxy for the actual doping range with dominant ferromagnetic correlations, 
     because spin-correlations are rather short range in this high-temperature regime. 
     In contrast, the Fourier transform of the structure factor obtained from high-resolution quantum gas microscopy would display a very flat behavior around $\Gamma$ and hence 
     would not serve as a reliable diagnostics, see also End Matter for data at lower temperatures.
\end{enumerate}

\emph{Energetics.} As a last point, we analyze the energetics, computable from single-particle quantities (see Supplemental Material \cite{Supplemental}). As has been exemplified with the triangle sketches in Fig.~\ref{fig:figure1}(a), the assumption of localized electrons forming a background that is modulated by mobile dopants suggests a profound relation between the metal-insulator crossover occurring at half-filling~\cite{Wietek2021,Downey2023} and the appearance of ferromagnetic correlations on the particle-doped side. We indeed find that, as expected, electrons tend to localize near half-filling, as illustrated by the pronounced decrease in the absolute magnitude of the kinetic energy $\text{E}_\text{kin}$ at $n=1$ in Fig.~\ref{fig:fig3}(c). This behavior leads to the formation of a maximum in the magnitude of $\text{E}_\text{kin}$ for $\delta n\!>\!0$. Moreover, the position of this maximum seems to approximately coincide with the maximum of the uniform susceptibility $\chi(\boldsymbol{\Gamma}, i\Omega = 0)$ upon particle doping, shown in Fig.~\ref{fig:fig3}(b). We also observe that electron dopants seem to be less mobile than hole dopants, as suggested by the particle-hole asymmetry of the kinetic energy. The potential energy $\text{E}_\text{pot}$, which is proportional to the double occupancy $D\!=\!\text{E}_\text{pot}/U$ for constant interaction, is following the expected behavior for a doped Mott insulator, i.e., it increases linearly with particle doping.

\emph{Conclusions and outlook.}
We analyzed spin correlation functions computed from complementary quantum many-body techniques and compared the results to recent quantum gas microscopy experiments on ultra-cold gases on a triangular lattice upon doping. For the real-space nearest-neighbor equal-time spin correlation function, we observed excellent quantitative agreement for two representative interaction values. Importantly, using D$\Gamma$A, we showed that the equal-time momentum space structure factors does not allow one to identify the doping regime where dominant ferromagnetic 
correlations take place, in contrast to the zero-frequency (static) response. These discrepancies demonstrated by our numerical results call for experiments complementary to quantum gas microscopy, 
such as spin-sensitive, frequency-resolved two-photon Bragg spectroscopy \cite{Carusotto2006,Hoinka2012,Yang2018,Rey2005,Cordobes2014,Corcovilos2010} 
or Raman spectroscopy \cite{Prichard2025}
as well as for measurements at lower temperatures (see End Matter \ref{sec:low_T}) for a complete determination of the nature of magnetic ordering.

\begin{acknowledgements}
\emph{Acknowledgements.} 
We thank Herbert E{\ss}l, Markus Greiner, Lev Haldar Kendrick, Martin Lebrat, Robin Scholle, Lukas Semmelrock, Alessandro Toschi, and Roser Valentí for insightful exchange. We thank Robin Scholle for critical reading of our manuscript, and the Greiner group for providing the experimental data. T.~S. acknowledges funding from the Deutsche Forschungsgemeinschaft (DFG) through research unit FOR5249 ``QUAST'' project No.~449872909 (Project P4). The authors gratefully acknowledge the scientific support and HPC resources provided by the computing service facility of the MPI-FKF, responsible for the Bordeaux cluster. This work was granted access to the HPC resources of TGCC and IDRIS under the allocation A0190510609 attributed by GENCI (Grand Equipement National de Calcul Intensif). The Flatiron Institute is a division of the Simons Foundation.
\end{acknowledgements}

\bibliography{main}

\clearpage
\setcounter{secnumdepth}{1}
\appendix

\begin{center}
    \textbf{\large End Matter}\\
\end{center}
\vspace{-0.9cm}
\section{Real space dependence and evolution of the spin correlation length and the susceptibility with electron doping}
\label{sec:xi}

\vspace{-0.6cm}
\begin{figure}[h!]
\centering
\includegraphics[width=.7\columnwidth]{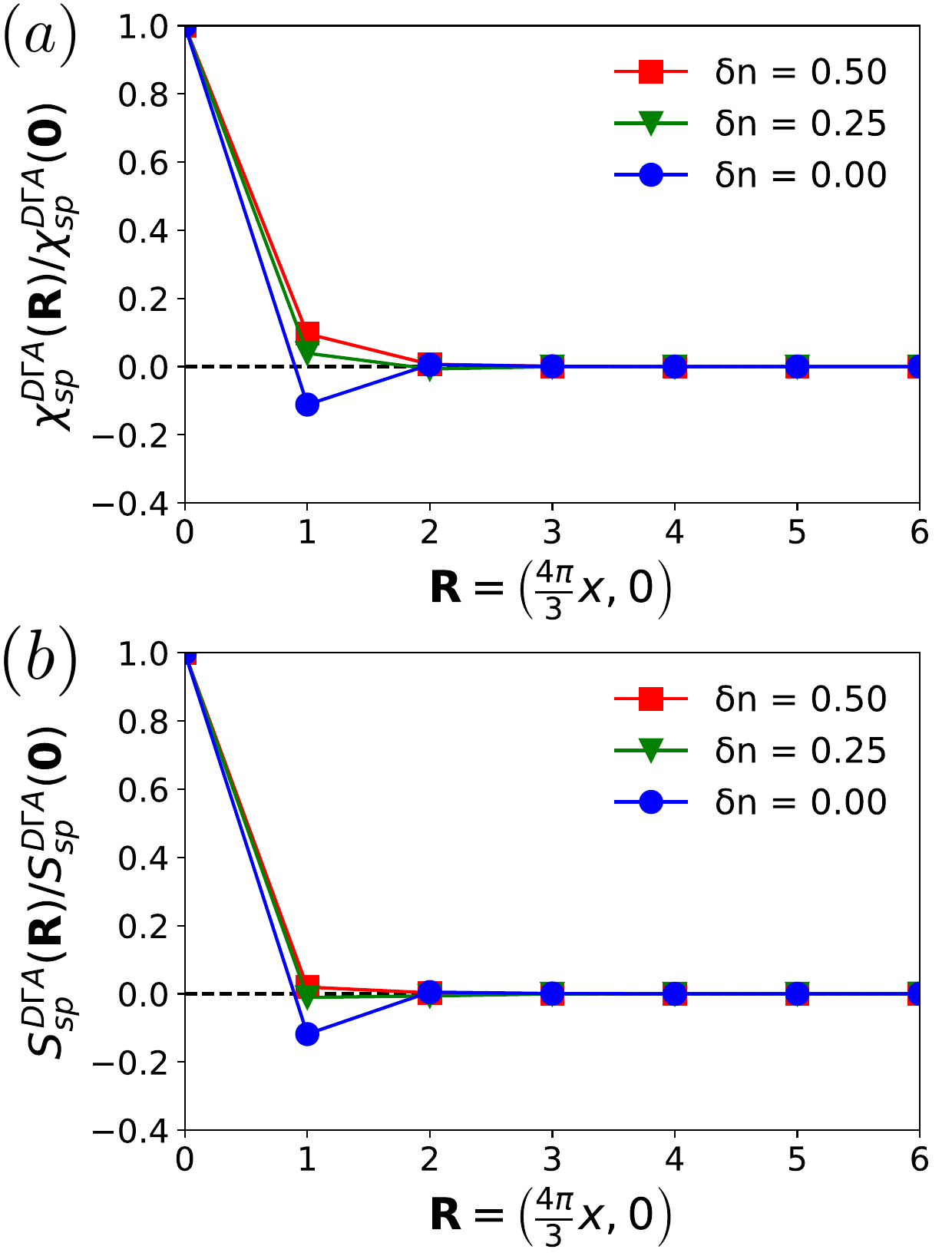}
\caption{Electron-doping evolution of the real-space D$\Gamma$A (a) static and (b) equal-time spin susceptibility normalized by their respective on-site values for $U/t=10$ and $T/t=0.5$.}
\label{fig:real_space}
\end{figure}

In order to investigate in more detail the remarkable agreement of diagrammatic and quantum embedded cluster methods on the nearest-neighbor spin structure factor in Fig.~\ref{fig:figure1}, we first analyze the real-space dependence of the (normalized) static spin susceptibility $\chi^\text{D$\Gamma$A}_\text{sp}(\mathbf{R})/\chi^\text{D$\Gamma$A}_\text{sp}(\mathbf{0})$ and equal-time spin structure factor $S^\text{D$\Gamma$A}_\text{sp}(\mathbf{R})/S^\text{D$\Gamma$A}_\text{sp}(\mathbf{0})$, respectively, calculated by means of D$\Gamma$A. They are presented in Fig.~\ref{fig:real_space} for a cut along the real-space $x$-axis, $U/t\!=\!10$, $T/t\!=\!0.5$ and several values of the doping. Both quantities display a qualitatively similar behavior: At half-filling $\delta n=0$, one observes a change of sign at the nearest-neighbor site w.r.t. the origin, indicating antiferromagnetic correlations. This behavior changes, in correspondence with Fig.~\ref{fig:figure1}, to ferromagnetic nearest-neighbor correlations for the electron-doped cases. Already without an explicit numeric extraction, one can infer from the heavy damping of the correlation function that the spin correlation length is very short.

A quantitative extraction of the spin correlation length $\xi_\text{sp}$ can be achieved by fitting with an Ornstein-Zernike form of the momentum-resolved static susceptibility around its maximum $\mathbf{Q}_\text{max}$ \cite{Zernike1916,Altland2008,Schaefer2021}:
\begin{equation}
    \chi_\text{sp}(\mathbf{q},i\Omega=0)=\frac{A}{\left(\mathbf{q}-\mathbf{Q}_\text{max}\right)^2+\xi_\text{sp}^{-2}}.
\end{equation}

The result of this fit for our D$\Gamma$A data is shown in Fig.~\ref{fig:e-dop-xi}(a). The first observation is that the correlation length is very short, as $\xi^\text{D$\Gamma$A}_\text{sp}\approx 0.1-0.4$ lattice spacings. This \textit{a posteriori} explains why the embedded cluster calculations are in perfect agreement with numerically exact techniques: the entirety of spatial correlations (on top of the temporal ones) is captured by the real-space cluster of $N_c\!=\!7$.
The second observation concerns the non-monotonous evolution of $\xi^\text{D$\Gamma$A}_\text{sp}$ with doping, which can be connected to the momentum-space structure of $\chi_\text{sp}^\text{D$\Gamma$A}(\mathbf{q},i\Omega=0)$ in Fig.~\ref{fig:static_chi_sp_BZ} and of its maximum shown in Figs.~\ref{fig:e-dop-xi}(b,c). Starting from half-filling, where the correlation length exhibits its largest value $\xi^\text{D$\Gamma$A}_\text{sp}\approx 0.4$ and the correlations are commensurate $\mathbf{Q}^\text{D$\Gamma$A}_\text{max}=\mathbf{K}$, it first drops to $\xi^\text{D$\Gamma$A}_\text{sp}\approx 0.1$. This reduction can be understood as the separation of the maximum in the momentum-dependent susceptibility from the commensurate $\mathbf{K}$-point to an incommensurate one, which effectively reduces the correlation length, since the maximum becomes broader \cite{SchaeferPhD,Schaefer2017}. The incommensurate peak becomes truly dominant at intermediate doping levels, where the correlation length also increases again. Eventually, when the incommensurate peak merges with the peak around the $\mathbf{\Gamma}$ point, $\xi^\text{D$\Gamma$A}_\text{sp}$ drops due to the same mechanism as described before, before growing and saturating around $\xi^\text{D$\Gamma$A}_\text{sp}\approx 0.4$ in the regime dominated by ferromagnetic fluctuations.

\onecolumngrid
\vspace{7pt}
\begin{center}
\includegraphics[width=0.95\textwidth]{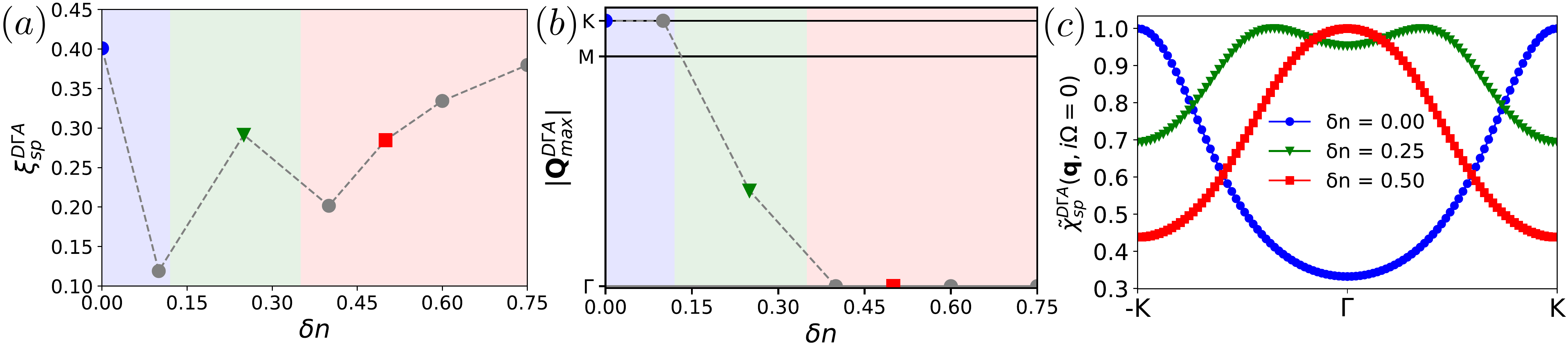}

\refstepcounter{figure}
\label{fig:e-dop-xi}

\begin{minipage}{1.0\textwidth}
\small
FIG.~\thefigure.
Electron-doping evolution of
(a) the D$\Gamma$A spin correlation length
$\xi^{\text{D}\Gamma\text{A}}_{\text{sp}}$ and
(b) the position of maximum of the D$\Gamma$A static spin susceptibility
$\chi(\mathbf{q},i\Omega=0)$ over the Brillouin zone (BZ).
(c) Electron-doping evolution of the normalized D$\Gamma$A static spin
susceptibility
$\tilde{\chi}(\mathbf{q},i\Omega=0)=
\chi(\mathbf{q},i\Omega=0)/
\chi(\mathbf{Q}_{\text{max}},i\Omega=0)$
along the $-K\Gamma K$ high-symmetry path of the BZ.
The high-symmetry points are
$\mathbf{\Gamma}\!=\!\left(0,0\right)$ and
$\mathbf{K}\!=\!\left(2\pi/3,2\pi/\sqrt{3}\right)$.
The blue shaded region indicates a guide to the eye for predominant
antiferromagnetic correlation, whereas green represents incommensurate,
and red ferromagnetic fluctuations, respectively.
\end{minipage}
\end{center}

\clearpage
\begin{figure*}[t!]
    \includegraphics[width=0.95\textwidth]{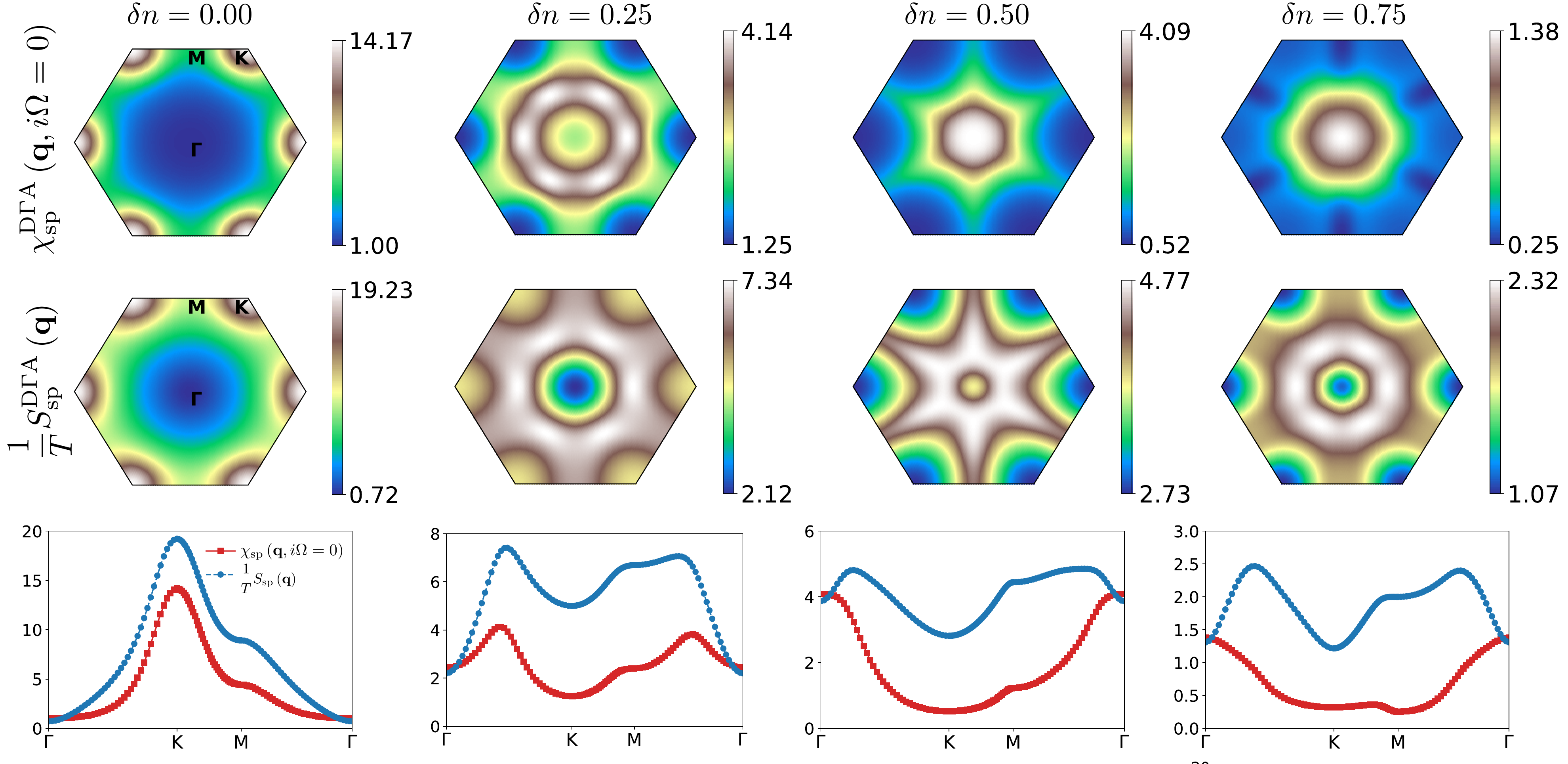}
    \caption{Electron-doping evolution of the $\mathbf{q}$-resolved D$\Gamma$A static (upper row) spin susceptibility $\chi(\mathbf{q},i\Omega=0)$ and equal-time (middle row) spin structure factor $S(\mathbf{q})$ over the Brillouin zone (BZ) and along the $\Gamma KM\Gamma$ high-symmetry path of the BZ (lower row) for $U/t\!=\!10.0$ and $T/t\!=\!0.1$. The high-symmetry points are $\mathbf{\Gamma}\!=\!\left(0,0\right)$, $\mathbf{M}\!=\!\left(0,2\pi/3\right)$ and $\mathbf{K}\!=\!\left(2\pi/3, 2\pi/\sqrt{3}\right)$.} 
    \label{fig:static_chi_sp_BZ_b10}
\end{figure*}

\twocolumngrid
\section{Results for lower temperature $T/t\!=\!0.1$}
\label{sec:low_T}

In order to investigate the tendency towards  ferromagnetic fluctuations (and their diagnostics with spin correlation functions), in Fig.~\ref{fig:static_chi_sp_BZ_b10}, analogously to Fig.~\ref{fig:static_chi_sp_BZ}, we show the electron-doping evolution of the spin structure factor and spin susceptibility for $U/t=10.0$ at the lower temperature $T/t=0.1$.

As for $T/t=0.5$, despite their strongly enhanced magnitudes, $\chi$ and $S$ show similar behavior at half-filling. However, the deviating features upon particle-doping are much more pronounced at lower $T$: (i) the strength of the incommensurate spin fluctuations forming the ``ring'' at $\delta n=0.25$ is modulated within the Brillouin zone, and (ii) it becomes even more apparent that, at large doping levels, the leading correlations indicated by the spin structure factor, as opposed to the ones of the spin susceptibility, are not ferromagnetic.

\begin{figure}[b!]
\centering
\includegraphics[width=.7\columnwidth]{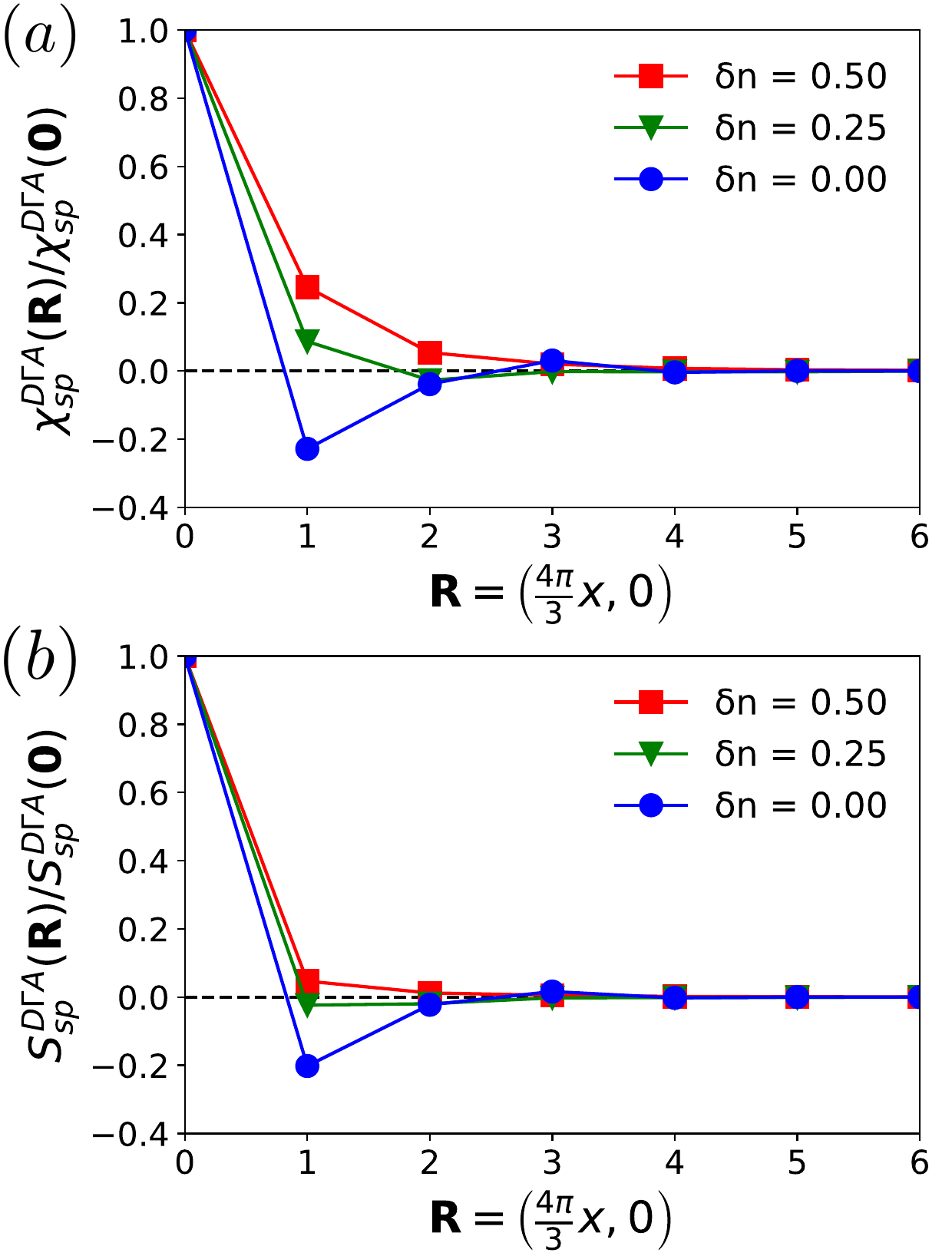}
\caption{Electron-doping evolution of the real-space D$\Gamma$A (a) static and (b) equal-time spin susceptibility normalized by their respective on-site values for $U/t=10$ and $T/t=0.1$.}
\label{fig:real_space_2}
\end{figure}

Let us stress here that, in complete analogy to the case at higher temperature addressed in the main text, the real-space equal-time correlation function still indicates a positive nearest-neighbor component for $\delta n=0.50$ and, hence, ferromagnetic fluctuations; see the real-space comparison in Fig.~\ref{fig:real_space_2} (analogously to Fig.~\ref{fig:real_space}). These data also demonstrate that a possible deviation between the behaviors of $\chi$ and $S$ in real space has the tendency to become even more pronounced at lower $T$.

\clearpage

\end{document}


\title{Only Time Can Tell: Zero-Frequency vs. Equal-Time Magnetic Correlations 
in the Triangular Lattice Fermi-Hubbard model and Cold Atoms Simulators\\
\textit{-- Supplemental Material --}}

\author{M.~O.~Malcolms\orcidlink{0000-0002-5502-8583}}
\thanks{Both authors contributed equally.}
\MPI
\author{Dominik Kiese\orcidlink{0000-0002-9263-8022}}
\thanks{Both authors contributed equally.}
\CCQ
\author{Henri Menke\orcidlink{0000-0001-5245-5400}}
\MPI
\MPCDF
\author{Nils Wentzell\orcidlink{0000-0003-3613-007X}}
\CCQ
\author{Julian Stobbe\orcidlink{0000-0002-5228-7993}}
\UH
\author{Maria Daghofer\orcidlink{0000-0001-9434-8937}}
\US
\author{Olivier Parcollet\orcidlink{0000-0002-0389-2660}}
\CCQ
\Saclay
\author{Georg Rohringer\orcidlink{0000-0002-4499-6693}}
\KC
\UH
\author{Michel Ferrero\orcidlink{0000-0003-1882-2881}}
\EP
\CDF
\author{Antoine Georges\orcidlink{0000-0001-9479-9682}}
\CDF
\CCQ
\EP
\UG
\author{Thomas Sch\"afer\orcidlink{0000-0002-1105-5619}}
\email{thomas.schaefer@tugraz.at}
\TUG
\MPI
\Trieste

\maketitle

In this Supplementary Material, we provide a detailed description of electron and hole dopants on an isolated triangular plaquette (Sec.~\ref{sec:plaquette}), the definition of the magnetic correlation functions (Sec.~\ref{sec:magnetic}), the technical details on the calculation of the lattice magnetic susceptibility in DMFT, the SCA, D$\Gamma$A, and CDMFT (Sec.~\ref{sec:DMFT_response}) and details for DiagMC (Sec.~\ref{sec:DiagMC}).

\section{Closed-loop motion of the dopant on the three-site triangular cluster}
\label{sec:plaquette}

In this section, we explicitly show, in the $U\rightarrow\infty$ limit, how the closed-loop motion of a single-hole (electron) dopant in the three-site triangular Hubbard cluster favors the antiferromagnetic (ferromagnetic) alignment between the spins of the nearest-neighbor sites of the dopant. 

\subsection{Single-hole dopant}

The Hamiltonian of the three-site triangular Hubbard cluster reads 
\begin{align}
    H_{\triangle}=&-t\sum_{\sigma}\left(c^{\dagger}_{1\sigma}c_{2\sigma}+c^{\dagger}_{1\sigma}c_{3\sigma}+c^{\dagger}_{2\sigma}c_{3\sigma}+\text{h.c}\right)\nonumber\\
    &+\mu\sum^{3}_{i=1,\sigma}n_{i\sigma}+U\sum^{3}_{i=1}n_{i\uparrow}n_{i\downarrow}
    \label{eq:Ham_triang_cluster}
\end{align}
where $t>0$ is the hopping amplitude between the nearest-neighbor sites, $U$ is local Coulomb repulsion, and $\mu$ is the chemical potential. $c^{(\dagger)}_{i\sigma}$ is the fermionic operator which annihilates (creates) an electron at the site $i$ with spin $\sigma$ and $n_{i\sigma}=c^{\dagger}_{i\sigma}c_{i\sigma}$ is the number operator at the site $i$ and spin $\sigma$. In this section, we consider this model in the $U\rightarrow\infty$ limit at half-filling. In this limit, the Coulomb repulsion freezes the electronic motion (charge mobility), giving rise to a Mott insulator. In addition, the on-site occupation equals 1, as the double occupation of a single-site becomes energetically unfavorable. 

\begin{figure}[t!]
    \centering
    \includegraphics[width=.15\textwidth]{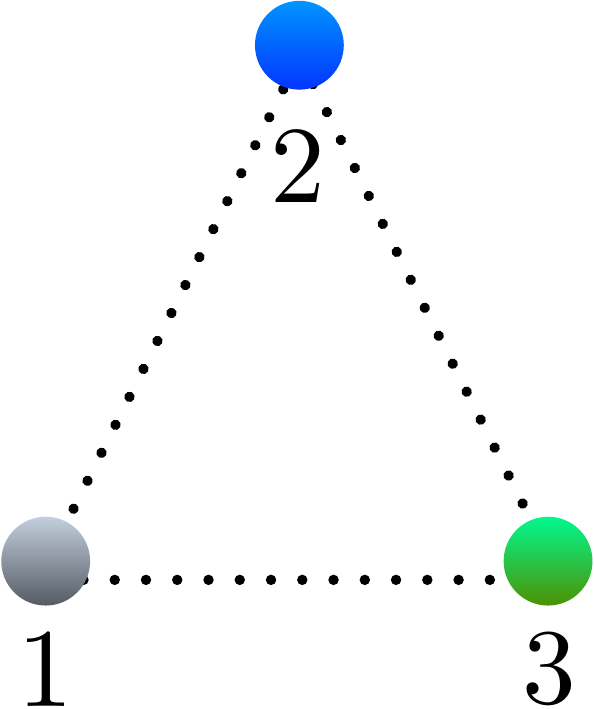}
    \caption{Schematic representation of the three-site Hubbard cluster with a single-hole dopant away from half-filling. In our convention the hole is located at the site $1$ while the other two sites, denotes $2$ and $3$, contain a single electron. Additionally, the blue and green dots represent electronic states with opposite spins.}
    \label{fig:tri_clus_hole}
\end{figure}

The removal of a single electron from the three-site triangular Hubbard cluster (or equivalently, the addition of a single-hole dopant) enables the remaining two electrons to hop over the cluster through energetically favorable tunneling processes via the empty site, i.e., without creating double occupied sites\footnote{Please note that as long as the electronic hopping process does not generate any double occupied sites, the energy of the system remains the same.}. An interesting aspect of this doped-enabled hopping process is the effect of the closed-loop motion of the remaining two electrons (or equivalently, of the single-hole dopant) on their spin configuration, which can be arranged in a spin-singlet (antiferromagnetic-like) or spin-triplet (ferromagnetic-like) state. The determination of the most favorable two-spin state can be understood as a  quantum interference effect owing to the wave-like quantum-mechanical nature of the electrons. Here, the interference between the quantum states of the three-site triangular Hubbard cluster before and after the closed-loop motion of the dopant selects the two-spin configuration of the cluster, where a constructive (destructive) interference leads to the favorable (unfavorable) spin state. In order to demonstrate this effect, in  this subsection, we compute the closed-loop motion of a single-hole dopant on a initial state of the three-site triangular Hubbard cluster. 

Let us assume that the initial state of the three-site triangular Hubbard cluster in the $U\rightarrow\infty$ limit and hosting a single-hole dopant reads 
\begin{equation}
    \left|\psi_{\triangle}\right\rangle =c_{2\sigma_{2}}^{\dagger}c_{3\sigma_{3}}^{\dagger}\left|0\right\rangle =\left|1\oslash;2\sigma_{2};3\sigma_{3}\right\rangle  
    \label{eq:init_triang_cluster_hole}
\end{equation}
where $c^{\dagger}_{j\sigma_{j}}$ is the fermionic operator that creates an electron at the site $j$ ($j=1,2,3$) with spin $\sigma_{j}$ and $\left|0\right\rangle$ denotes the vacuum state, i.e, the state without particles.  In this notation, the hole is located at the site $1$, and the other two electrons are at the sites $2$ and $3$, see Fig~\ref{fig:tri_clus_hole}. For completeness, on  the right-hand side of Eq.~(\ref{eq:init_triang_cluster_hole}) we also display the corresponding bra notation (in the first quantization language), which also represents the initial state of the three-site triangular cluster, with $\oslash$ describing the hole dopant. 

The closed-loop motion of the single-hole dopant in the three-site triangular Hubbard cluster is equivalent to tunneling the electron from site $2$ to site $1$ $\left(2\sigma_{2}\rightarrow1\sigma_{2}\right)$, followed by tunneling the electron from site $3$ to site $2$ $\left(3\sigma_{3}\rightarrow2\sigma_{3}\right)$, and finally tunneling the electron from site $1$ to site $3$ $\left(1\sigma_{1}\rightarrow3\sigma_{1}\right)$. Please note that since the hopping process in Eq.~(\ref{eq:Ham_triang_cluster}) is spin conserving, the resulting closed-loop motion also preserves the spin. This process corresponds to an electronic third-order hopping process, which is mathematically described by the following operator: 
\begin{equation}
    \hat{T}_{\circlearrowleft}=t^{3}\left(c_{3\sigma_{2}}^{\dagger}c_{1\sigma_{2}}\right)\left(c_{2\sigma_{3}}^{\dagger}c_{3\sigma_{3}}\right)\left(c_{1\sigma_{2}}^{\dagger}c_{2\sigma_{2}}\right).
    \label{eq:3rd_ord_hopping}
\end{equation}

To obtain the action of the third-order hopping term in Eq.~(\ref{eq:3rd_ord_hopping}) on the initial state of the three-site triangular Hubbard cluster in Eq.~(\ref{eq:init_triang_cluster_hole}), we sequentially compute, from right to left, the action of each pair of fermionic operators in Eq.~(\ref{eq:3rd_ord_hopping}) on the initial state in Eq.~\eqref{eq:init_triang_cluster_hole} as follows:

\begin{enumerate}
    \item Spin-conserving tunneling of an electron from the site $2$ to the site $1$: 
    \begin{align}
    c_{1\sigma_{2}}^{\dagger}c_{2\sigma_{2}}\left|\psi_{\triangle}\right\rangle &=c_{1\sigma_{2}}^{\dagger}c_{2\sigma_{2}}c_{2\sigma_{2}}^{\dagger}c_{3\sigma_{3}}^{\dagger}\left|0\right\rangle \nonumber \\
    &=c_{1\sigma_{2}}^{\dagger}c_{3\sigma_{3}}^{\dagger}c_{2\sigma_{2}}c_{2\sigma_{2}}^{\dagger}\left|0\right\rangle \nonumber\\
    &=c_{1\sigma_{2}}^{\dagger}c_{3\sigma_{3}}^{\dagger}\left(1-n_{2\sigma_{2}}\right)\left|0\right\rangle \nonumber \\
    &=c_{1\sigma_{2}}^{\dagger}c_{3\sigma_{3}}^{\dagger}\left|0\right\rangle \nonumber \\
    &=\left|1\sigma_{2};2\oslash;3\sigma_{3}\right\rangle. 
    \label{eq:hole_2_to_1}
    \end{align}
    
    \item Spin-conserving tunneling of an electron from the site $3$ to the site $2$:
    \begin{align}
    c_{2\sigma_{3}}^{\dagger}c_{3\sigma_{3}}\left|1\sigma_{2};2\oslash;3\sigma_{3}\right\rangle&=c_{2\sigma_{3}}^{\dagger}c_{3\sigma_{3}}c_{1\sigma_{2}}^{\dagger}c_{3\sigma_{3}}^{\dagger}\left|0\right\rangle \nonumber \\
    &=-c_{2\sigma_{3}}^{\dagger}c_{1\sigma_{2}}^{\dagger}c_{3\sigma_{3}}c_{3\sigma_{3}}^{\dagger}\left|0\right\rangle \nonumber \\
    &=-c_{2\sigma_{3}}^{\dagger}c_{1\sigma_{2}}^{\dagger}\left(1-n_{3\sigma_{3}}\right)\left|0\right\rangle \nonumber \\
    &=-c_{2\sigma_{3}}^{\dagger}c_{1\sigma_{2}}^{\dagger}\left|0\right\rangle \nonumber\\
    &=e^{i\pi}\left|1\sigma_{2};2\sigma_{3};3\oslash\right\rangle.
    \label{eq:hole_3_to_2}
    \end{align}
    Note that the extra sign emerges due to the odd number of permutations of fermionic operators, i.e, when we swapped $c_{3\sigma_3}$ with $c^{\dagger}_{1\sigma_2}$ in the second line of Eq.~(\ref{eq:hole_3_to_2}). 
    \item Spin-conserving tunneling of an electron from the site $1$ to the site $3$:
    \begin{align}
    e^{i\pi}c_{3\sigma_{2}}^{\dagger}c_{1\sigma_{2}}\left|1\sigma_{2};2\sigma_{3};3\oslash\right\rangle&=
    -c_{3\sigma_{2}}^{\dagger}c_{1\sigma_{2}}c_{2\sigma_{3}}^{\dagger}c_{1\sigma_{2}}^{\dagger}\left|0\right\rangle \nonumber \\ &=c_{3\sigma_{2}}^{\dagger}c_{2\sigma_{3}}^{\dagger}c_{1\sigma_{2}}c_{1\sigma_{2}}^{\dagger}\left|0\right\rangle \nonumber \\
    &=c_{3\sigma_{2}}^{\dagger}c_{2\sigma_{3}}^{\dagger}\left(1-n_{1\sigma_{2}}\right)\left|0\right\rangle \nonumber \\
    &=c_{3\sigma_{2}}^{\dagger}c_{2\sigma_{3}}^{\dagger}\left|0\right\rangle \nonumber \\
    &=-c_{2\sigma_{3}}^{\dagger}c_{3\sigma_{2}}^{\dagger}\left|0\right\rangle \nonumber \\
    &=e^{i\pi}\left|1\oslash;2\sigma_{3};3\sigma_{2}\right\rangle. 
    \label{eq:hole_1_to_3}
    \end{align}
\end{enumerate}
From Eqs.~(\ref{eq:hole_2_to_1})-(\ref{eq:hole_1_to_3}), we find that the action of the third-order hopping term (closed-loop motion), Eq.~(\ref{eq:3rd_ord_hopping}), on the initial state of the three-site triangular cluster, Eq.~(\ref{eq:init_triang_cluster_hole}), is given by   
\begin{equation}
    \hat{T}_{\circlearrowleft}\left|1\oslash;2\sigma_{2};3\sigma_{3}\right\rangle =e^{i\pi}\left|1\oslash;2\sigma_{3};3\sigma_{2}\right\rangle.  
    \label{eq:action_T_hole}
\end{equation}
From Eq.~\eqref{eq:action_T_hole}, we conclude that the closed-loop motion of the single-hole dopant in the three-site triangular Hubbard cluster has two effects: (i) it exchanges the spin states between the sites 2 and 3; and (ii) produces a final state that is out of phase in relation to the initial one, which is a direct consequence of the odd number of permutations of the fermionic operators induced by the third-order hopping process. These two effects allow us to conveniently express the action of Eq.~\eqref{eq:action_T_hole} as follows:
\begin{equation}
    \hat{T}_{\circlearrowleft}\left|1\oslash;2\sigma_{2};3\sigma_{3}\right\rangle =e^{i\pi}\hat{P}_{23}\left|1\oslash;2\sigma_{2};3\sigma_{3}\right\rangle 
\end{equation}
where
\begin{equation}
    \hat{P}_{23}\left|1\oslash;2\sigma_{2};3\sigma_{3}\right\rangle =\left|1\oslash;2\sigma_{3};3\sigma_{2}\right\rangle  
    \label{eq:P23}
\end{equation}
is the permutation operator that swaps the spin states between sites 2 and 3.

Due to the SU$(2)$ spin-rotation symmetry of the Hubbard Hamiltonian, the two-electron Hilbert space of the three-site triangular Hubbard cluster separates into spin-singlet and spin-triplet sectors. While the spin-singlet sector is antisymmetric under spin exchange, the spin-triplet is symmetric. Hence, if the initial spin state of the three-site triangular cluster is a spin-singlet state, $\left|\psi^{23}_{s}\right\rangle $, between sites 2 and 3, i.e.,
\begin{equation}
    \left|\psi_{\triangle}\right\rangle =\left|1\oslash\right\rangle \otimes\left|\psi^{23}_{s}\right\rangle, 
\end{equation}
the action of the closed-loop third-order hopping process produces a final state which constructively interferes with the initial one, i.e.,
\begin{align}
    \hat{T}_{\circlearrowleft}\left|\psi_{\triangle}\right\rangle &=\hat{T}_{\circlearrowleft}\left|1\oslash\right\rangle \otimes\left|\psi_{s}^{23}\right\rangle \nonumber\\ 
    &=e^{i\pi}\left|1\oslash\right\rangle \otimes\left(\hat{P}_{23}\left|\psi_{s}^{23}\right\rangle \right)\nonumber\\
    &=\left|1\oslash\right\rangle \otimes\left|\psi_{s}^{23}\right\rangle 
    \label{eq:action_on_singlet}
\end{align}
where $\otimes$ stands for the outer product between the hole state at site 1 and the spin-singlet state of sites 2 and 3.

In conclusion, from Eq.~\eqref{eq:action_on_singlet} we find that the closed-loop motion of the single-hole dopant in the three-site triangular Hubbard cluster, at the $U\rightarrow\infty$ limit, induces a cluster state composed of a hole coupled to a spin-singlet state, which is commonly termed an antiferromagnetic polaron. 

\subsection{Single-electron dopant}

As in the single-hole dopant case, the addition of a single-electron dopant to the half-filled three-site triangular Hubbard cluster also enables energetically favorable electronic tunneling processes via moving one electron from the double occupied site to a single occupied one, i.e, without creating two double occupied sites and an empty one\footnote{Please note that as long as the electronic hopping process does not generate two double occupied sites, the energy of the system remains the same.}. This hopping process can also be viewed as the tunneling of the double occupied site, which is commonly called a doublon, over the sites of the three-site triangular Hubbard cluster. Additionally, similarly to the single-hole dopant case, the closed-loop motion of the single doublon over the three-site triangular Hubbard cluster also selects the two-spin configuration of the two single-occupied sites, as a consequence of the constructive interference between the initial quantum state of the cluster and the one after the closed-loop motion of the single doublon. In order to demonstrate this effect, in this subsection, we compute the closed-loop motion of a single doublon on a initial state of the three-site triangular cluster. 

\begin{figure}[t!]
    \centering
    \includegraphics[width=.15\textwidth]{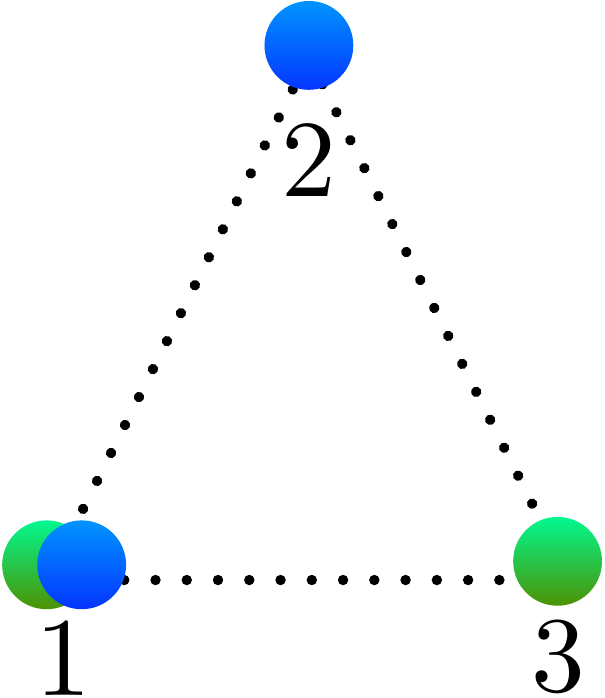}
    \caption{Schematic representation of the three-site Hubbard cluster with a single-electron dopant away from half-filling. In our convention the doublon is located at the site $1$ while the other two sites, denotes $2$ and $3$, contain a single electron. Additionally, the blue and green dots represent electronic states with opposite spins.}
    \label{fig:tri_clus_doublon}
\end{figure}

Let us assume that the initial state of the three-site triangular Hubbard cluster in the $U\rightarrow\infty$ limit and hosting a single doublon reads\footnote{To be more generic, we assume that the spin state of site 2 is opposite to site 3. However, if one assumes that both spin states are the same, the results we derive here remain unchanged.}
\begin{align}
    \left|\psi_{\triangle}\right\rangle =c_{1\sigma}^{\dagger}c_{1\bar{\sigma}}^{\dagger}c_{2\sigma}^{\dagger}c_{3\bar{\sigma}}^{\dagger}\left|0\right\rangle =\left|D_{1};2\sigma3\bar{\sigma}\right\rangle 
    \label{eq:init_triang_cluster_doublon}
\end{align}
where $c^{\dagger}_{j\sigma}$ is the fermionic operator that creates an electron at the site $j$ ($j=1,2,3$) with spin $\sigma$, $\bar{\sigma}$ denotes the opposite spin projection to $\sigma$, and $\left|0\right\rangle$ represents the vacuum state, i.e, the state without particles. In this notation, the doublon,
\begin{equation}
    \hat{D}_{j}=c_{j\sigma}^{\dagger}c_{j\bar{\sigma}}^{\dagger},
    \label{eq:doublon_op}
\end{equation}
is located at the site $1$, and the other two electrons are at the sites $2$ and $3$, see Fig~\ref{fig:tri_clus_doublon}. For completeness, on  the right-hand side of Eq.~(\ref{eq:init_triang_cluster_doublon}) we also display the corresponding bra notation (in the first quantization language), which also represents the initial state of the three-site triangular cluster, with $D_{j}$ describing the doublon at the site $j$.

The closed-loop motion of the single doublon in the three-site triangular Hubbard cluster is equivalent to (i) tunneling one electron from the double occupied site $1$ to the single occupied site $2$ $\left(1\bar{\sigma}\rightarrow2\bar{\sigma}\right)$, followed by (ii) tunneling one electron from the double occupied site $2$ to the single occupied site $3$ $\left(2\sigma\rightarrow3\sigma\right)$, and finally (iii) tunneling one electron from the double occupied site $3$ to the single occupied site $1$ $\left(3\bar{\sigma}\rightarrow1\bar{\sigma}\right)$. Additionally, the hopping process of an electron from a double occupied site to a single occupied site always respects the Pauli principle. This process corresponds to an electronic third-order hopping process, which is mathematically described by the following operator:
\begin{equation}
    \hat{T}_{\circlearrowleft}=t^{3}\left(c_{1\bar{\sigma}}^{\dagger}c_{3\bar{\sigma}}\right)\left(c_{3\sigma}^{\dagger}c_{2\sigma}\right)\left(c_{2\bar{\sigma}}^{\dagger}c_{1\bar{\sigma}}\right).
    \label{eq:3rd_ord_hopping_doublon}
\end{equation}

To obtain the action of the third-order hopping term in Eq.~(\ref{eq:3rd_ord_hopping_doublon}) on the initial state of the three-site triangular Hubbard cluster in Eq.~(\ref{eq:init_triang_cluster_doublon}), we sequentially compute, from right to left, the action of each pair of fermionic operators in Eq.~(\ref{eq:3rd_ord_hopping_doublon}) on the initial state in Eq.~\eqref{eq:init_triang_cluster_doublon}, as follows:
\begin{enumerate}
    \item Pauli-allowed tunneling of an electron from the double occupied site $1$ to the single occupied site at $2$:
    \begin{align}
    c_{2\bar{\sigma}}^{\dagger}c_{1\bar{\sigma}}\left|\psi_{\triangle}\right\rangle&=c_{2\bar{\sigma}}^{\dagger}c_{1\bar{\sigma}}c_{1\sigma}^{\dagger}c_{1\bar{\sigma}}^{\dagger}c_{2\sigma}^{\dagger}c_{3\bar{\sigma}}^{\dagger}\left|0\right\rangle \nonumber \\
    &=-c_{2\bar{\sigma}}^{\dagger}c_{1\sigma}^{\dagger}c_{1\bar{\sigma}}c_{1\bar{\sigma}}^{\dagger}c_{2\sigma}^{\dagger}c_{3\bar{\sigma}}^{\dagger}\left|0\right\rangle \nonumber\\
    &=-c_{2\bar{\sigma}}^{\dagger}c_{1\sigma}^{\dagger}\left(1-n_{1\bar{\sigma}}\right)c_{2\sigma}^{\dagger}c_{3\bar{\sigma}}^{\dagger}\left|0\right\rangle \nonumber \\
    &=-c_{1\sigma}^{\dagger}c_{2\sigma}^{\dagger}c_{2\bar{\sigma}}^{\dagger}c_{3\bar{\sigma}}^{\dagger}\left|0\right\rangle \nonumber \\
    &=-c_{1\sigma}^{\dagger}\hat{D}_{2}c_{3\bar{\sigma}}^{\dagger}\left|0\right\rangle \nonumber \\
    &=-\left|1\sigma,D_{2},3\bar{\sigma}\right\rangle. 
    \label{eq:doublon_1_to_2}
    \end{align}

    \item Pauli-allowed tunneling of an electron from the double occupied site $2$ to the single occupied site at $3$:
    \begin{align}
    -c_{3\sigma}^{\dagger}c_{2\sigma}\left|1\sigma,D_{2},3\bar{\sigma}\right\rangle&=-c_{3\sigma}^{\dagger}c_{2\sigma}c_{1\sigma}^{\dagger}c_{2\sigma}^{\dagger}c_{2\bar{\sigma}}^{\dagger}c_{3\bar{\sigma}}^{\dagger}\left|0\right\rangle \nonumber \\
    &=c_{3\sigma}^{\dagger}c_{1\sigma}^{\dagger}c_{2\sigma}c_{2\sigma}^{\dagger}c_{2\bar{\sigma}}^{\dagger}c_{3\bar{\sigma}}^{\dagger}\left|0\right\rangle \nonumber \\
    &=c_{3\sigma}^{\dagger}c_{1\sigma}^{\dagger}\left(1-n_{2\sigma}\right)c_{2\bar{\sigma}}^{\dagger}c_{3\bar{\sigma}}^{\dagger}\left|0\right\rangle \nonumber \\
    &=c_{3\sigma}^{\dagger}c_{1\sigma}^{\dagger}c_{2\bar{\sigma}}^{\dagger}c_{3\bar{\sigma}}^{\dagger}\left|0\right\rangle \nonumber \\
    &=c_{1\sigma}^{\dagger}c_{2\bar{\sigma}}^{\dagger}c_{3\sigma}^{\dagger}c_{3\bar{\sigma}}^{\dagger}\left|0\right\rangle \nonumber \\
    &=c_{1\sigma}^{\dagger}c_{2\bar{\sigma}}^{\dagger}\hat{D}_{3}\left|0\right\rangle \nonumber \\
    &=\left|1\sigma,2\bar{\sigma},D_{2}\right\rangle. 
    \label{eq:doublon_2_to_3}
    \end{align}

    \item Pauli-allowed tunneling of an electron from the double occupied site $3$ to the single occupied site at $1$:
    \begin{align}
    c_{1\bar{\sigma}}^{\dagger}c_{3\bar{\sigma}}\left|1\sigma,2\bar{\sigma},D_{2}\right\rangle&=c_{1\bar{\sigma}}^{\dagger}c_{3\bar{\sigma}}c_{1\sigma}^{\dagger}c_{2\bar{\sigma}}^{\dagger}c_{3\sigma}^{\dagger}c_{3\bar{\sigma}}^{\dagger}\left|0\right\rangle \nonumber \\ 
    &=-c_{1\bar{\sigma}}^{\dagger}c_{1\sigma}^{\dagger}c_{2\bar{\sigma}}^{\dagger}c_{3\sigma}^{\dagger}c_{3\bar{\sigma}}c_{3\bar{\sigma}}^{\dagger}\left|0\right\rangle \nonumber \\
    &=-c_{1\bar{\sigma}}^{\dagger}c_{1\sigma}^{\dagger}c_{2\bar{\sigma}}^{\dagger}c_{3\sigma}^{\dagger}\left(1-n_{3\bar{\sigma}}\right)\left|0\right\rangle \nonumber \\
    &=-c_{1\bar{\sigma}}^{\dagger}c_{1\sigma}^{\dagger}c_{2\bar{\sigma}}^{\dagger}c_{3\sigma}^{\dagger}\left|0\right\rangle \nonumber \\
    &=c_{1\sigma}^{\dagger}c_{1\bar{\sigma}}^{\dagger}c_{2\bar{\sigma}}^{\dagger}c_{3\sigma}^{\dagger}\left|0\right\rangle \nonumber \\
    &=\hat{D}_{1}c_{2\bar{\sigma}}^{\dagger}c_{3\sigma}^{\dagger}\left|0\right\rangle \nonumber \\
    &=\left|D_{1};2\bar{\sigma}3\sigma\right\rangle.
    \label{eq:doublon_3_to_1}
    \end{align}
\end{enumerate}
From Eqs.~(\ref{eq:doublon_1_to_2})-(\ref{eq:doublon_3_to_1}), we find that the action of the third-order hopping term (closed-loop motion), Eq.~(\ref{eq:3rd_ord_hopping_doublon}), on the initial state of the three-site triangular Hubbard cluster, Eq.~(\ref{eq:init_triang_cluster_doublon}), is given by
\begin{equation}
    \hat{T}_{\circlearrowleft}\left|D_{1};2\sigma3\bar{\sigma}\right\rangle =\hat{P}_{23}\left|D_{1};2\sigma3\bar{\sigma}\right\rangle 
    \label{eq:action_T_doublon}
\end{equation}
where $\hat{P}_{23}$ is the permutation operator that exchanges the spin states between sites 2 and 3 defined in Eq.~\eqref{eq:P23}.

From Eq.~\eqref{eq:action_T_doublon}, we conclude that the closed-loop motion of the single doublon in the three-site triangular Hubbard cluster corresponds solely to the permutation between the spin states of sites 2 and 3. Additionally, in contrast to the single-hole dopant case [see Eq.~\eqref{eq:action_T_hole}], for the single doublon, the action of Eq.~(\ref{eq:action_T_doublon}) does not lead to an extra phase $e^{i\pi}$ to the final state, which is a consequence of the even number of permutations of the fermionic operators induced by this third-order hopping process. Hence, if the initial spin state of the three-site triangular cluster is a spin-triplet state, $\left|\psi^{23}_{T}\right\rangle $, between sites 2 and 3, i.e.,
\begin{equation}
    \left|\psi_{\triangle}\right\rangle =\left|1\oslash\right\rangle \otimes\left|\psi^{23}_{T}\right\rangle, 
\end{equation}
the action of the closed-loop third-order hopping process produces a final state which constructively interferes with the initial one, i.e.,
\begin{align}
    \hat{T}_{\circlearrowleft}\left|\psi_{\triangle}\right\rangle &=\hat{T}_{\circlearrowleft}\left|1\oslash\right\rangle \otimes\left|\psi_{T}^{23}\right\rangle \nonumber\\ 
    &=\left|1\oslash\right\rangle \otimes\left(\hat{P}_{23}\left|\psi_{T}^{23}\right\rangle \right)\nonumber\\
    &=\left|1\oslash\right\rangle \otimes\left|\psi_{T}^{23}\right\rangle 
    \label{eq:action_on_triplet}
\end{align} 
where $\otimes$ stands for the outer product between the doublon state at site 1 and the spin-triplet state between sites 2 and 3.

In conclusion, from Eq.~\eqref{eq:action_on_triplet} we find that the closed-loop motion of a single doublon in the three-site triangular Hubbard cluster, at the $U\rightarrow\infty$ limit, induces a cluster state composed of a double occupied site (doublon) coupled to a spin-triplet state, which is commonly termed a ferromagnetic polaron.

\section{Definition of the magnetic correlation functions}
\label{sec:magnetic}

\subsection{Dynamical magnetic susceptibility}
In momentum and imaginary-time space, the dynamical magnetic susceptibility for an SU(2) spin symmetric phase is defined as\footnote{Strictly speaking, the dynamical susceptibility is defined as the time-ordered correlation function of the fluctuations ($\delta O(\tau)=O(\tau)-\langle O\rangle$) of a given observable ($O$) (e.g., the magnetization or electronic density) about its equilibrium expectation value. Since we consider the magnetic susceptibility only in the paramagnetic phase, $\langle M\rangle=0$ by symmetry, and hence $\delta M=M$.}
\begin{equation}
    \chi_{\text{M}}\left(\mathbf{q},\tau\right)=\left\langle T_{\tau}\left[M_{z}\left(\mathbf{q},\tau\right)M_{z}\left(-\mathbf{q},0\right)\right]\right\rangle 
    \label{eq:chi_dyn_tau}
\end{equation}
where $T_{\tau}$ is the time-ordering operator in the imaginary-time $\tau$, 
\begin{equation}
    M_{z}\left(\mathbf{q},\tau\right)=n_{\mathbf{q},\uparrow}\left(\tau\right)-n_{\mathbf{q},\downarrow}\left(\tau\right)
    \label{eq:Sq_z_tau}
\end{equation}
is the lattice magnetization operator along the $z$-direction\footnote{Please note that the magnetization operator along the $z$-direction only differs from the spin operator along the same direction by a factor of $2$, i.e., $M_z=2S_z$.}, with 
\begin{equation}
    n_{\mathbf{q},\sigma}\left(\tau\right)=c^{\dagger}_{\mathbf{q},\sigma}\left(\tau\right)c_{\mathbf{q},\sigma}\left(\tau\right)
    \label{eq:nq_tau}
\end{equation}
and $c^{\left(\dagger\right)}_{\mathbf{q},\sigma}\left(\tau\right)$ being, respectively, the number and the creation (annihilation) fermionic operator  of an electron with spin $\sigma$ at the momentum $\mathbf{q}$ of the Brillouin zone (BZ) and imaginary-time $\tau$. Writing explicitly the dynamical magnetic susceptibility in terms of the creation and annihilation fermionic operators, one obtains:
\begin{equation}
    \chi_{\text{M}}\left(\mathbf{q},\tau\right)=\chi^{\mathbf{q},\tau}_{\uparrow\uparrow}+\chi^{\mathbf{q},\tau}_{\downarrow\downarrow}-\chi^{\mathbf{q},\tau}_{\uparrow\downarrow}-\chi^{\mathbf{q},\tau}_{\downarrow\uparrow}
    \label{eq:chi_sp_from_components}
\end{equation}
where the spin components of the dynamical magnetic susceptibility  $\chi_{\sigma\sigma^{\prime}}^{\mathbf{q},\tau}$ are given by 
\begin{equation}
    \chi_{\sigma\sigma^{\prime}}^{\mathbf{q},\tau}=\left\langle T_{\tau}\left[c_{\mathbf{q},\sigma}^{\dagger}\left(\tau\right)c_{\mathbf{q},\sigma}\left(\tau\right)c_{-\mathbf{q},\sigma^{\prime}}^{\dagger}\left(0\right)c_{\mathbf{-q}\sigma^{\prime}}\left(0\right)\right]\right\rangle. 
    \label{chi_spin_comp}
\end{equation}
For an SU(2) spin-symmetric Hamiltonian, one can show that only the $\uparrow\uparrow$ and $\uparrow\downarrow$ spin-components of the dynamical magnetic susceptibility are linearly independent~\cite{Rohringer2013}, i.e.,
\begin{equation}
    \chi^{\mathbf{q},\tau}_{\uparrow\uparrow}=\chi^{\mathbf{q},\tau}_{\downarrow\downarrow}
    \label{eq:SU2_1}
\end{equation}
and 
\begin{equation}
    \chi^{\mathbf{q},\tau}_{\uparrow\downarrow}=\chi^{\mathbf{q},\tau}_{\downarrow\uparrow},
    \label{eq:SU2_2}
\end{equation}
and consequently, Eq.~\eqref{eq:chi_sp_from_components} becomes
\begin{equation}
    \chi_{\text{M}}\left(\mathbf{q},\tau\right)=2\chi_{\text{m}}\left(\mathbf{q},\tau\right).
    \label{eq:chi_m_SU2}
\end{equation}
where\footnote{We conveniently define $\chi_{\text{m}}$ in Eq.~\eqref{eq:chi_aux}, since this is the quantity that is usually computed in DMFT calculations. However, it is important to note that this quantity corresponds to half of the actual magnetic susceptibility. }  
\begin{equation}
    \chi_\text{m}\left(\mathbf{q},\tau\right)=\chi^{\mathbf{q},\tau}_{\uparrow\uparrow}-\chi^{\mathbf{q},\tau}_{\uparrow\downarrow}.
    \label{eq:chi_aux}
\end{equation}

Fourier transforming Eq.~\eqref{eq:chi_dyn_tau}, we obtain that, in frequency space, the dynamical magnetic susceptibility reads  
\begin{equation}
    \chi_{\text{M}}\left(\mathbf{q},i\Omega\right)=\int_{0}^{\beta}e^{i\Omega\tau}\chi_{\text{M}}\left(\mathbf{q},\tau\right)d\tau
    \label{eq:chi_sp_q_omega}
\end{equation}
where $\Omega=2\pi nT$ represents the bosonic Matsubara frequencies with $n\in\mathbb{Z}$. Since these frequencies are discrete, the inverse Fourier transform of Eq.~\eqref{eq:chi_sp_q_omega} is given by the following sum
\begin{equation}
    \chi_{\text{M}}\left(\mathbf{q},\tau\right)=T\sum_{\Omega}e^{-i\Omega\tau}\chi_{\text{M}}\left(\mathbf{q},i\Omega\right).
    \label{eq:Fourier_omega_to_tau}
\end{equation}

\subsection{Equal-time magnetic susceptibility}
 The equal-time magnetic susceptibility $S\left(\mathbf{q}\right)$, which is often also called the magnetic structure factor,  is defined as
 \begin{equation}
     S_{\text{M}}\left(\mathbf{q}\right)=\left\langle M_{z}\left(\mathbf{q}\right)M_{z}\left(-\mathbf{q}\right)\right\rangle 
     \label{eq:equal_time_suscep}
 \end{equation}
 where $M_{z}\left(\mathbf{q}\right)$ is the lattice magnetization operator along the $z$-direction. From Eq.~\eqref{eq:chi_dyn_tau}, one straightforwardly obtains that this magnetic correlation function, Eq.~\eqref{eq:equal_time_suscep}, reads from the dynamical magnetic susceptibility in the imaginary-time domain as follows:
 \begin{align}
     S_{\text{M}}\left(\mathbf{q}\right)=\lim_{\tau\rightarrow0^{+}}\chi_{\text{M}}\left(\mathbf{q},\tau\right). 
     \label{eq:lim_tau_0}
\end{align}
Additionally, inserting Eq.~\eqref{eq:Fourier_omega_to_tau} into Eq.~\eqref{eq:lim_tau_0}, one also finds that the equal-time magnetic susceptibility, Eq.~\eqref{eq:equal_time_suscep},  can be directly obtained from the dynamical magnetic susceptibility on the Matsubara axis, Eq.~\eqref{eq:chi_sp_q_omega}, as a Matsubara sum:
\begin{equation}
    S_{\text{M}}\left(\mathbf{q}\right)=T\sum_{\Omega}\chi_{\text{M}}\left(\mathbf{q},i\Omega\right).
    \label{eq:S_from_chi_mSum}
\end{equation}

\subsection{Relation between the equal-time and static magnetic susceptibility for spin conserving Hamiltonians}

In momentum space, the lattice spin operator reads
\begin{equation}
    M_{z}\left(\mathbf{q}\right)=\frac{1}{\sqrt{N}}\sum_{j}e^{-i\mathbf{q}\cdot\mathbf{R}_{j}}M_{z,j}
\end{equation}
where $\mathbf{R}_{j}$ denotes the position of the lattice site $j$, $N$ is the total number of lattice sites and $\mathbf{q}$ is a momentum vector of the Brillouin zone (BZ). $M_{z,j}$ is the $z$-component of the magnetization operator at the site $j$. At $\mathbf{q}=\mathbf{\Gamma}=\left(0,0\right)$,
\begin{equation}
    M_{z}\left(\mathbf{\Gamma}\right)=\frac{1}{\sqrt{N}}\sum_{j}M_{z,j}=\frac{M_{z}^{\text{tot}}}{\sqrt{N}},
\end{equation}
this operator corresponds to the total magnetization operator $M_{z}^{\text{tot}}$ along the z-direction. For a spin conserving system, i.e., 
\begin{equation}
    \left[\begin{array}{cc}
\mathcal{H}, & M_{z}^{\text{tot}}\end{array}\right]=0,
\end{equation}
the total magnetization operator is time-independent,i.e., 
\begin{equation}
    \frac{\partial}{\partial\tau}M_{z}^{\text{tot}}\left(\tau\right)=\left[\begin{array}{cc}
\mathcal{H}, & M_{z}^{\text{tot}}\end{array}\right]=0,
\end{equation}
which directly implies that the $z$-component of the lattice magnetization operator at the $\mathbf{\Gamma}$-point of the BZ does not change over time.

Under these considerations, the dynamical magnetic correlation function, Eq.~\eqref{eq:chi_sp_q_omega}, at the $\mathbf{\Gamma}$-point only displays a static contribution, i.e.,
\begin{align}
    \chi_{\text{M}}\left(\mathbf{\Gamma},i\Omega\right)&=\int_{0}^{\beta}\left\langle M_{z}\left(\mathbf{\Gamma},\tau\right)M_{z}\left(\mathbf{\mathbf{\Gamma}},0\right)\right\rangle e^{i\Omega\tau}d\tau,\nonumber\\
    &=\left\langle \left(M_{z}\left(\mathbf{\Gamma},0\right)\right)^{2}\right\rangle \int_{0}^{\beta}e^{i\Omega\tau}d\tau,\nonumber\\
    &=\beta\frac{\left\langle \left(M_{z}^{\text{tot}}\right)^{2}\right\rangle }{N}\delta_{\Omega,0},\nonumber\\
    &=\chi_{\text{M}}\left(\mathbf{\Gamma},i\Omega=0\right)\delta_{\Omega,0},
\end{align}
and it is directly proportional to the equal-time response, Eq.~\eqref{eq:equal_time_suscep}, as follows:
\begin{align}
    S_{\text{M}}\left(\mathbf{\Gamma}\right)&=T\sum_{\Omega}\chi_{\text{M}}\left(\mathbf{\Gamma},i\Omega\right),\nonumber\\
    &=T\chi_{\text{M}}\left(\mathbf{\Gamma},i\Omega=0\right).
    \label{eq:relation_at_Gamma}
\end{align}
Note that these quantities are proportional because, at the $\mathbf{\Gamma}$-point, the conserved total magnetization has no dynamics, so all spectral weight resides at zero frequency. Additionally, this relation, Eq.~\eqref{eq:relation_at_Gamma}, is also a direct consequence of the fluctuation-dissipation theorem~\cite{kubo1966fluctuation} and provides a consistent way to check numerical calculations where the static susceptibility is obtained from the bosonic Matsubara summation of the dynamical susceptibility, Eq.~\eqref{eq:S_from_chi_mSum}, over a finite frequency grid. 

\section{Magnetic susceptibilities in DMFT, D$\Gamma$A, and CDMFT}
\label{sec:DMFT_response}

\subsection{DMFT lattice spin susceptibility}
In dynamical mean-field theory (DMFT)~\cite{Georges1992,Georges1996}, (half of) the lattice magnetic susceptibility, Eq.~\eqref{eq:chi_m_SU2}, is computed through the lattice version of the Bethe-Salpeter equation (BSE)~\cite{Georges1996,Rohringer2013, Rohringer2018} as follows\footnote{Please note that for each momentum $\mathbf{q}$ and bosonic Matsubara frequency $\Omega$, the r.h.s.  of Eq.~\eqref{eq:BSE_sp} represents a matrix inversion in the subspace of the fermionic frequencies $\nu$ and $\nu^{\prime}$, followed by a summation over the same fermionic degrees of freedom.}:
\begin{equation}
    \chi_{\text{m}}^{\mathbf{\tilde{q}}\tilde{\Omega}}=T^{2}\sum_{\nu\nu^{\prime}}\left[T^{2}\Gamma_{\text{m}}^{\tilde{\Omega}\nu\nu'}+\left(\chi_{0}^{\mathbf{\tilde{q}}\tilde{\Omega}\nu\nu'}\right)^{-1}\right]^{-1}
    \label{eq:BSE_sp}
\end{equation}
where $T$ is the temperature, $\Omega = 2\pi nT$ and $\nu^{(\prime)} = (2n+1)\pi T$ are, respectively, the bosonic and fermionic Matsubara frequencies with $n\in\mathbb{Z}$. $\Gamma_{\text{m}}^{\Omega\nu\nu'}$ is the impurity magnetic irreducible vertex in the particle-hole channel~\cite{Rohringer2013, Rohringer2018}, and
\begin{equation}
    \chi^{\mathbf{q}\Omega\nu'}_{0}=-T^{-1}\sum_{\mathbf{k}}G^{\text{DMFT}}_{\mathbf{k},\nu'}G^{\text{DMFT}}_{\mathbf{k}+\mathbf{q},\nu'+\Omega}
    \label{eq:gen_bubble_dmft}
\end{equation}
is the generalized DMFT bubble contribution~\cite{Rohringer2013}, where 
\begin{equation}
    G^{\text{DMFT}}_{\mathbf{k},\nu}=\left(i\nu+\mu-\epsilon_{\mathbf{k}}-\Sigma^{\text{DMFT}}_{\nu}\right)^{-1}
\end{equation}
is the interacting DMFT Green function with $\mu$ being the chemical potential, $\epsilon_{\mathbf{k}}$ being the non-interacting lattice dispersion, and $\Sigma_{\nu}^{\text{DMFT}}$ being the DMFT (impurity) self-energy.  

\subsubsection{How do we extract the dynamical vertex?} 

The determination of the impurity magnetic irreducible vertex in the particle-hole channel requires the inversion of the local (impurity) Bethe-Salpeter equation (BSE). To this aim, one first computes the corresponding generalized impurity susceptibility tensor, whose components, in the particle-hole convention, explicitly reads~\cite{Rohringer2012, Rohringer2013, Rohringer2018, tprf_triqs}
\begin{align}
    \chi_{\text{ph},\sigma\sigma^{\prime}}^{\Omega\nu\nu'}&=\int_{0}^{\beta}d\tau_{1}d\tau_{2}d\tau_{3}e^{-i\nu\tau_{1}}e^{i\left(\nu+\Omega\right)\tau_{2}}e^{-i\left(\nu'+\Omega\right)\tau_{3}}\nonumber\\
        &\times \left\langle T_{\tau}c^{\dagger}_{\sigma}\left(\tau_{1}\right)c_{\sigma}\left(\tau_{2}\right)c^{\dagger}_{\sigma^{\prime}}\left(\tau_{3}\right)c_{\sigma^{\prime}}\left(0\right)\right\rangle \nonumber\\
        &-\frac{\delta_{\Omega,0}}{\beta}\int^{\beta}_{0}d\tau_{1}d\tau_{4}e^{i\nu\tau_{1}}e^{i\nu^{\prime}\tau_{4}}\nonumber\\
        &\times \left\langle T_{\tau}c_{\sigma}\left(\tau_{1}\right)c^{\dagger}_{\sigma}\left(0\right)\right\rangle \left\langle T_{\tau}c_{\sigma^{\prime}}\left(\tau_{4}\right)c^{\dagger}_{\sigma^{\prime}}\left(0\right)\right\rangle 
        \label{eq:imp_gen_suscep}
\end{align}
where $\tau_{j}$ $(j=1,2,3)$ are imaginary times, $\beta=1/T$ and $\Omega$ are bosonic frequencies. $\nu$ and $\nu^{\prime}$ are fermionic frequencies, and $c_{\sigma}^{(\dagger)}$ is the annihilation (creation) fermionic operator of an electron on the impurity site with spin $\sigma=\uparrow,\downarrow$. We note that the last term is composed of the product of two single-particle Green functions,
\begin{equation}
    G_{\sigma}\left(\tau_{1},\tau_{2}\right)=-\left\langle T_{\tau}c_{\sigma}\left(\tau_{1}\right)c^{\dagger}_{\sigma}\left(\tau_{2}\right)\right\rangle, 
\end{equation}
while the two-particle term can be directly calculated with the impurity solver. In this work, we adopt the continuous-time interaction expansion (CT-INT)~\cite{Rubtsov2005} quantum Monte Carlo impurity solver~\cite{Gull2011} implemented in the open-source TRIQS library~\cite{triqs} and we also follow the same convention for the two-particle correlation functions as in the Two-Particle Response Function Toolbox (TPRF)~\cite{tprf_triqs} of the TRIQS library.

In a SU(2)-symmetric phase, which is the case of this work, the impurity irreducible vertex $\Gamma_{\text{m}}^{\Omega\nu\nu'}$ is easily defined as~\cite{Rohringer2012, Rohringer2013}  
\begin{equation}
    \Gamma_{\text{m}}^{\tilde{\Omega}\nu\nu'}=\beta^{2}\left(\left[\chi_{\text{m}}^{\tilde{\Omega}\nu\nu'}\right]^{-1}-\left[\chi_{0}^{\tilde{\Omega}\nu\nu'}\right]^{-1}\right)
\end{equation}
where 
\begin{equation}
    \chi_{\text{m}}^{\Omega\nu\nu'}	=\chi_{\text{ph},\uparrow\uparrow}^{\Omega\nu\nu'}-\chi_{\text{ph},\uparrow\downarrow}^{\Omega\nu\nu'}
\end{equation}
and $\beta=1/T$.

\subsection{Strong coupling approximation (SCA) of the DMFT lattice spin susceptibility}

An alternative way of computing the DMFT lattice magnetic susceptibility, i.e., of evaluating the BSE in Eq.~\eqref{eq:BSE_sp} with the impurity irreducible vertex $\Gamma_{\text{m}}^{\Omega\nu\nu'}$, is via the polarization function. A complete derivation restricted to SU(2)-symmetric single-band models is given in the Appendix of Ref.~\cite{Krien2019}. Here, we provide a more compact derivation, which does not rely on any particular symmetry.

\subsubsection{Notation}

Since the bosonic transfer momentum $\mathbf{q}$ and frequency $\Omega$ are conserved along the particle-hole ladder, we treat all four-point objects at fixed $(\mathbf{q},\Omega)$ as matrices in the fermionic frequencies $\nu,\nu'$, and suppress the index $\Omega$ in the following. Products are understood as matrix products, $\left[AB\right]^{\nu\nu'}=\sum_{\nu''}A^{\nu\nu''}B^{\nu''\nu'}$, and $\mathbb{1}^{\nu\nu'}=\delta_{\nu\nu'}$. As in the previous subsections, lattice quantities carry the momentum label $\mathbf{q}$, while impurity (local) quantities do not. The lattice bubble is diagonal in the fermionic frequencies, $\chi_{0}^{\mathbf{q}\nu\nu'}=\delta_{\nu\nu'}\chi_{0}^{\mathbf{q}\nu}$, with $\chi_{0}^{\mathbf{q}\nu}$ given by Eq.~\eqref{eq:gen_bubble_dmft}. At DMFT self-consistency, the impurity bubble $\chi_{0}^{\nu\nu'}$ entering the definition of $\Gamma_{\text{m}}^{\Omega\nu\nu'}$ coincides with the momentum average of the lattice bubble, $\chi_{0}^{\nu\nu'}=\frac{1}{N}\sum_{\mathbf{q}}\chi_{0}^{\mathbf{q}\nu\nu'}$. We denote the purely non-local part of the bubble by
\begin{equation}
    \chi_{0,\text{nl}}^{\mathbf{q}\nu\nu'}=\chi_{0}^{\mathbf{q}\nu\nu'}-\chi_{0}^{\nu\nu'},
    \label{eq:chi0_nonlocal}
\end{equation}
which vanishes upon summation over $\mathbf{q}$.

Finally, we introduce the full (reducible) magnetic vertex $F_{\text{m}}$ via the generalized susceptibility, $\chi_{\text{m}}=\chi_{0}-T^{2}\chi_{0}F_{\text{m}}\chi_{0}$, both on the impurity ($F_{\text{m}}^{\nu\nu'}$) and on the lattice ($F_{\text{m}}^{\mathbf{q}\nu\nu'}$). Within this convention, the local BSE that defines $\Gamma_{\text{m}}$ reads
\begin{equation}
    F_{\text{m}}=\Gamma_{\text{m}}-T^{2}\,\Gamma_{\text{m}}\chi_{0}F_{\text{m}}.
    \label{eq:local_BSE_F}
\end{equation}

\subsubsection{Ladder equation for the full vertex}

Inserting the impurity vertex $\Gamma_{\text{m}}$ into the lattice BSE for $F_{\text{m}}^{\mathbf{q}}$ yields the ladder equation
\begin{equation}
    F_{\text{m}}^{\mathbf{q}}=\Gamma_{\text{m}}-T^{2}\,\Gamma_{\text{m}}\chi_{0}^{\mathbf{q}}F_{\text{m}}^{\mathbf{q}},
    \label{eq:ladder_F}
\end{equation}
which is equivalent to Eq.~\eqref{eq:BSE_sp}. Eliminating $\Gamma_{\text{m}}$ by means of the local BSE, Eq.~\eqref{eq:local_BSE_F}, i.e., $\Gamma_{\text{m}}=\left(\mathbb{1}-T^{2}F_{\text{m}}\chi_{0}\right)^{-1}F_{\text{m}}$, one finds
\begin{equation}
    F_{\text{m}}^{\mathbf{q}}=\left(\mathbb{1}-T^{2}F_{\text{m}}\chi_{0}\right)^{-1}F_{\text{m}}\left(\mathbb{1}-T^{2}\chi_{0}^{\mathbf{q}}F_{\text{m}}^{\mathbf{q}}\right),
\end{equation}
which one straightforwardly rewrites as
\begin{equation}
    F_{\text{m}}^{\mathbf{q}}=F_{\text{m}}-T^{2}\,F_{\text{m}}\chi_{0,\text{nl}}^{\mathbf{q}}F_{\text{m}}^{\mathbf{q}}.
    \label{eq:ladder_F_nonlocal}
\end{equation}
Eq.~\eqref{eq:ladder_F_nonlocal} is the standard way of computing $F_{\text{m}}^{\mathbf{q}}$ within the ladder variant of D$\Gamma$A.

\subsubsection{Single-boson exchange decomposition}

From the single-boson exchange (SBE) formalism, we know that there exists an alternative decomposition of the full vertex,
\begin{equation}
    F_{\text{m}}=\Lambda_{\text{m}}+\nabla_{\text{m}},
\end{equation}
where $\Lambda_{\text{m}}$ is irreducible with respect to the bare interaction $U$ in the magnetic channel, and $\nabla_{\text{m}}$ is the corresponding interaction-reducible part\footnote{We use $\Lambda_{\text{m}}$ for the interaction-irreducible vertex, rather than $T$, to avoid confusion with the temperature.}. The same decomposition holds for the impurity and lattice vertices. Substituting it into the right-hand side of Eq.~\eqref{eq:ladder_F_nonlocal}, one finds
\begin{align}
    F_{\text{m}}^{\mathbf{q}}=\;&\Lambda_{\text{m}}-T^{2}\,\Lambda_{\text{m}}\chi_{0,\text{nl}}^{\mathbf{q}}\Lambda_{\text{m}}^{\mathbf{q}}\nonumber\\
    &+\nabla_{\text{m}}-T^{2}\,\Lambda_{\text{m}}\chi_{0,\text{nl}}^{\mathbf{q}}\nabla_{\text{m}}^{\mathbf{q}}\nonumber\\
    &-T^{2}\,\nabla_{\text{m}}\chi_{0,\text{nl}}^{\mathbf{q}}\Lambda_{\text{m}}^{\mathbf{q}}\nonumber\\
    &-T^{2}\,\nabla_{\text{m}}\chi_{0,\text{nl}}^{\mathbf{q}}\nabla_{\text{m}}^{\mathbf{q}}.
    \label{eq:SBE_split}
\end{align}
The second line is interaction reducible and contributes to $\nabla_{\text{m}}^{\mathbf{q}}$, whereas the first line is interaction irreducible and contributes to $\Lambda_{\text{m}}^{\mathbf{q}}$. In the following, we only need the equation for the latter,
\begin{equation}
    \Lambda_{\text{m}}^{\mathbf{q}}=\Lambda_{\text{m}}-T^{2}\,\Lambda_{\text{m}}\chi_{0,\text{nl}}^{\mathbf{q}}\Lambda_{\text{m}}^{\mathbf{q}},
    \label{eq:ladder_Lambda}
\end{equation}
which is analogous to Eq.~\eqref{eq:ladder_F_nonlocal}.

\subsubsection{Ladder equation for the Hedin vertex}

From the interaction-irreducible vertex one obtains the Hedin (irreducible three-point) vertices,
\begin{equation}
    \gamma_{\text{m}}^{\mathbf{q}}=\mathbb{1}-T^{2}\,\Lambda_{\text{m}}^{\mathbf{q}}\chi_{0}^{\mathbf{q}},\qquad
    \gamma_{\text{m}}^{\prime\,\mathbf{q}}=\mathbb{1}-T^{2}\,\chi_{0}^{\mathbf{q}}\Lambda_{\text{m}}^{\mathbf{q}},
    \label{eq:Hedin_def}
\end{equation}
and analogously $\gamma_{\text{m}}$ and $\gamma'_{\text{m}}$ on the impurity, with $\Lambda_{\text{m}}$ and $\chi_{0}$. The three-leg vertices with one fermionic frequency follow as $\gamma_{\text{m}}^{\mathbf{q}\Omega\nu}=\sum_{\nu'}\gamma_{\text{m}}^{\mathbf{q}\Omega\nu\nu'}$ and $\gamma_{\text{m}}^{\prime\,\mathbf{q}\Omega\nu}=\sum_{\nu'}\gamma_{\text{m}}^{\prime\,\mathbf{q}\Omega\nu'\nu}$. Eq.~\eqref{eq:ladder_Lambda} implies a ladder equation for $\gamma_{\text{m}}^{\mathbf{q}}$:
\begin{align}
    \gamma_{\text{m}}^{\mathbf{q}}&=\mathbb{1}-T^{2}\,\Lambda_{\text{m}}^{\mathbf{q}}\chi_{0}^{\mathbf{q}}\nonumber\\
    &=\mathbb{1}-T^{2}\left(\Lambda_{\text{m}}-T^{2}\,\Lambda_{\text{m}}\chi_{0,\text{nl}}^{\mathbf{q}}\Lambda_{\text{m}}^{\mathbf{q}}\right)\left(\chi_{0}+\chi_{0,\text{nl}}^{\mathbf{q}}\right)\nonumber\\
    &=\mathbb{1}-T^{2}\,\Lambda_{\text{m}}\chi_{0}-T^{2}\,\Lambda_{\text{m}}\chi_{0,\text{nl}}^{\mathbf{q}}+T^{4}\,\Lambda_{\text{m}}\chi_{0,\text{nl}}^{\mathbf{q}}\Lambda_{\text{m}}^{\mathbf{q}}\chi_{0}^{\mathbf{q}}\nonumber\\
    &=\gamma_{\text{m}}-T^{2}\,\Lambda_{\text{m}}\chi_{0,\text{nl}}^{\mathbf{q}}\left(\mathbb{1}-T^{2}\,\Lambda_{\text{m}}^{\mathbf{q}}\chi_{0}^{\mathbf{q}}\right)\nonumber\\
    &=\gamma_{\text{m}}-T^{2}\,\Lambda_{\text{m}}\chi_{0,\text{nl}}^{\mathbf{q}}\gamma_{\text{m}}^{\mathbf{q}}.
    \label{eq:ladder_gamma}
\end{align}
For brevity, we have focused on $\gamma_{\text{m}}^{\mathbf{q}}$; the equation for $\gamma_{\text{m}}^{\prime\,\mathbf{q}}$ follows analogously.

\subsubsection{Polarization and magnetic susceptibility}

From the Hedin vertex one computes the (generalized) polarization, $P_{\text{m}}^{\mathbf{q}}=\chi_{0}^{\mathbf{q}}\gamma_{\text{m}}^{\mathbf{q}}=\gamma_{\text{m}}^{\prime\,\mathbf{q}}\chi_{0}^{\mathbf{q}}$, and analogously $P_{\text{m}}=\chi_{0}\gamma_{\text{m}}$ on the impurity. Using the ladder equation, Eq.~\eqref{eq:ladder_gamma}, $P_{\text{m}}^{\mathbf{q}}$ evaluates to
\begin{align}
    P_{\text{m}}^{\mathbf{q}}&=\chi_{0}^{\mathbf{q}}\gamma_{\text{m}}^{\mathbf{q}}\nonumber\\
    &=\left(\chi_{0}+\chi_{0,\text{nl}}^{\mathbf{q}}\right)\left(\gamma_{\text{m}}-T^{2}\,\Lambda_{\text{m}}\chi_{0,\text{nl}}^{\mathbf{q}}\gamma_{\text{m}}^{\mathbf{q}}\right)\nonumber\\
    &=P_{\text{m}}+\chi_{0,\text{nl}}^{\mathbf{q}}\gamma_{\text{m}}^{\mathbf{q}}-T^{2}\,\chi_{0}\Lambda_{\text{m}}\chi_{0,\text{nl}}^{\mathbf{q}}\gamma_{\text{m}}^{\mathbf{q}}\nonumber\\
    &=P_{\text{m}}+\left(\mathbb{1}-T^{2}\,\chi_{0}\Lambda_{\text{m}}\right)\chi_{0,\text{nl}}^{\mathbf{q}}\gamma_{\text{m}}^{\mathbf{q}}\nonumber\\
    &=P_{\text{m}}+\gamma'_{\text{m}}\chi_{0,\text{nl}}^{\mathbf{q}}\gamma_{\text{m}}^{\mathbf{q}},
    \label{eq:ladder_P}
\end{align}
where, in the third line, we used Eq.~\eqref{eq:ladder_gamma} once more to combine $\chi_{0,\text{nl}}^{\mathbf{q}}\gamma_{\text{m}}-T^{2}\chi_{0,\text{nl}}^{\mathbf{q}}\Lambda_{\text{m}}\chi_{0,\text{nl}}^{\mathbf{q}}\gamma_{\text{m}}^{\mathbf{q}}=\chi_{0,\text{nl}}^{\mathbf{q}}\gamma_{\text{m}}^{\mathbf{q}}$.

The physical polarization is obtained by summing over the fermionic frequencies, in the same way as the susceptibility in Eq.~\eqref{eq:BSE_sp}, $P_{\text{m}}^{\mathbf{q}\Omega}=T^{2}\sum_{\nu\nu'}P_{\text{m}}^{\mathbf{q}\Omega\nu\nu'}$. It determines the screened interaction $W_{\text{m}}^{\mathbf{q}\Omega}$ via the bosonic Dyson equation, and $W_{\text{m}}^{\mathbf{q}\Omega}$ is directly related to the magnetic susceptibility. In the sign convention of Eq.~\eqref{eq:BSE_sp}, where the bare magnetic vertex is $-U$,
\begin{equation}
    \chi_{\text{m}}^{\mathbf{q}\Omega}=\frac{P_{\text{m}}^{\mathbf{q}\Omega}}{1-U P_{\text{m}}^{\mathbf{q}\Omega}},\qquad
    W_{\text{m}}^{\mathbf{q}\Omega}=\frac{-U}{1-U P_{\text{m}}^{\mathbf{q}\Omega}}=-U-U^{2}\chi_{\text{m}}^{\mathbf{q}\Omega}.
    \label{eq:chi_from_P}
\end{equation}
For numerical purposes, it therefore suffices to solve the equations for $\gamma_{\text{m}}^{\mathbf{q}}$ and $P_{\text{m}}^{\mathbf{q}}$. Although it may seem more convoluted, this way of computing the susceptibility is equivalent to the BSE-based formula, Eq.~\eqref{eq:BSE_sp}.

\subsubsection{Strong-coupling approximation}

If the lattice Hedin vertex is restricted to its local contribution, $\gamma_{\text{m}}^{\mathbf{q}}\approx\gamma_{\text{m}}$, i.e., if one neglects the second term in Eq.~\eqref{eq:ladder_gamma}, Eq.~\eqref{eq:ladder_P} reduces to
\begin{equation}
    P_{\text{m}}^{\mathbf{q}\Omega}\approx P_{\text{m}}^{\Omega}+T^{2}\sum_{\nu}\gamma_{\text{m}}^{\prime\,\Omega\nu}\,\chi_{0,\text{nl}}^{\mathbf{q}\Omega\nu}\,\gamma_{\text{m}}^{\Omega\nu},
    \label{eq:SC_formula}
\end{equation}
where we used that $\chi_{0,\text{nl}}^{\mathbf{q}}$ is diagonal in the fermionic frequencies, and $P_{\text{m}}^{\Omega}=T^{2}\sum_{\nu\nu'}P_{\text{m}}^{\Omega\nu\nu'}$ is the impurity polarization. This is the polarization formula known from the $\gamma^{2}$-TRILEX method, except that the non-local bubble contains the DMFT Green function instead of the TRILEX one. It has been shown that this approximation is sufficient to recover the effective magnetic exchange at strong coupling~\cite{Krien2019}; hence the name strong-coupling (SC) formula. Note that Eq.~\eqref{eq:SC_formula} only requires the local three-point vertex $\gamma_{\text{m}}^{\Omega\nu}$ as input instead of the local four-point vertex $\Gamma_{\text{m}}^{\Omega\nu\nu'}$, which strongly reduces the numerical cost.

\subsection{Ladder D$\Gamma$A lattice spin susceptibility}
Before we discuss how we compute the D$\Gamma$A lattice magnetic susceptibility, we first briefly introduce the charge and density susceptibilities, and the local sum rules which are fulfilled by the charge and spin susceptibilities. 

\subsubsection{Lattice charge susceptibility}

In momentum and imaginary-time space, the dynamical charge susceptibility is defined as 
\begin{align}
    \chi_{\text{ch}}\left(\mathbf{q},\tau\right)&=\left\langle T_{\tau}\left[n\left(\mathbf{q},\tau\right)n\left(-\mathbf{q},0\right)\right]\right\rangle \nonumber \\&-\left\langle n\left(\mathbf{q}\right)\right\rangle \left\langle n\left(-\mathbf{q}\right)\right\rangle     
\end{align}
where $T_{\tau}$ is the time-ordering operator in the imaginary-time $\tau$, and 
\begin{equation}
    n\left(\mathbf{q},\tau\right)=n_{\downarrow}\left(\mathbf{q},\tau\right)+n_{\downarrow}\left(\mathbf{q},\tau\right)
\end{equation}
is the total number operator at the momentum $\mathbf{q}$ of the Brillouin zone (BZ) and imaginary-time $\tau$, with $n_{\sigma}\left(\mathbf{q},\tau\right)$ defined in Eq.~\eqref{eq:nq_tau}. Writing explicitly the dynamical charge susceptibility in terms of the creation and annihilation fermionic operators, one obtains: 
\begin{equation}
    \chi_{\text{ch}}\left(\mathbf{q},\tau\right)=\chi^{\mathbf{q},\tau}_{\uparrow\uparrow}+\chi^{\mathbf{q},\tau}_{\downarrow\downarrow}+\chi^{\mathbf{q},\tau}_{\uparrow\downarrow}+\chi^{\mathbf{q},\tau}_{\downarrow\uparrow}
    \label{eq:chi_ch_comp}
\end{equation}
where the spin components of the dynamical charge susceptibility are defined in Eq.~\eqref{chi_spin_comp}. Now, considering a SU(2) spin-symmetric Hamiltonian [see Eqs.~\eqref{eq:SU2_1} and \eqref{eq:SU2_2}], the charge susceptibility becomes
\begin{equation}
    \chi_{\text{ch}}\left(\mathbf{q},\tau\right)=2\chi_{\text{d}}\left(\mathbf{q},\tau\right)
    \label{eq:chi_ch_SU2}
\end{equation}
where 
\begin{equation}
    \chi_\text{d}\left(\mathbf{q},\tau\right)=\chi^{\mathbf{q},\tau}_{\uparrow\uparrow}+\chi^{\mathbf{q},\tau}_{\uparrow\downarrow},
    \label{eq:chi_aux_ch}
\end{equation}
which is often referred to as the susceptibility in the density channel\footnote{We conveniently define $\chi_{\text{d}}$ in Eq.~\eqref{eq:chi_aux_ch}, since this is the quantity that is usually computed in DMFT calculations; however, it is important to note that this quantity corresponds to half of the actual charge susceptibility.}. Please note that to obtain the charge susceptibility in frequency space, one performs the same Fourier transformation as in Eq.~\eqref{eq:chi_sp_q_omega} with only replacing $\chi_{\text{M}}$ by $\chi_{\text{ch}}$. The same is valid for Eq.~\eqref{eq:S_from_chi_mSum}.  

\subsubsection{Lattice charge susceptibility in DMFT}
In dynamical mean-field theory (DMFT)~\cite{Georges1992,Georges1996}, the lattice susceptibility in the density channel, Eq.~\eqref{eq:chi_aux_ch}, is computed through the lattice version of the Bethe-Salpeter equation (BSE)~\cite{Georges1996,Rohringer2013, Rohringer2018} as follows:
\begin{equation}
    \chi_{\text{d}}^{\mathbf{\tilde{q}}\tilde{\Omega}}=T^{2}\sum_{\nu\nu^{\prime}}\left[T^{2}\Gamma_{\text{d}}^{\tilde{\Omega}\nu\nu'}+\left(\chi_{0}^{\mathbf{\tilde{q}}\tilde{\Omega}\nu\nu'}\right)^{-1}\right]^{-1}
    \label{eq:BSE_d}
\end{equation}
where $T$ is the temperature, $\Omega = 2\pi nT$ and $\nu^{(\prime)} = (2n+1)\pi T$ are, respectively, the bosonic and fermionic Matsubara frequencies with $n\in\mathbb{Z}$. $\chi^{\mathbf{q}\Omega\nu'}_{0}$ is the generalized DMFT bubble contribution~\cite{Rohringer2013} defined in Eq.~\eqref{eq:gen_bubble_dmft}, and $\Gamma_{\text{d}}^{\Omega\nu\nu'}$ is the impurity density irreducible vertex in the particle-hole channel~\cite{Rohringer2013, Rohringer2018}, which, in a SU(2)-symmetric phase, can be extracted from the inversion of the local (impurity) BSE as follows~\cite{Rohringer2012, Rohringer2013}:
\begin{equation}
    \Gamma_{\text{d}}^{\tilde{\Omega}\nu\nu'}=\beta^{2}\left(\left[\chi_{\text{d}}^{\tilde{\Omega}\nu\nu'}\right]^{-1}-\left[\chi_{0}^{\tilde{\Omega}\nu\nu'}\right]^{-1}\right)
\end{equation}
where 
\begin{equation}
    \chi_{\text{d}}^{\Omega\nu\nu'}	=\chi_{\text{ph},\uparrow\uparrow}^{\Omega\nu\nu'}+\chi_{\text{ph},\uparrow\downarrow}^{\Omega\nu\nu'}.
\end{equation}
and $\beta=1/T$.

\subsubsection{Sum-rule for the local equal-time magnetic and charge susceptibilities}

When we sum up over all wave vectors $\mathbf{q}$ and all bosonic Matsubara frequencies $\Omega$ of the magnetic and charge lattice susceptibilities, we straightforwardly obtain the local equal-time correlation functions, namely
\begin{align}
    \frac{T}{N}\sum_{\mathbf{q},\Omega}\chi_{\text{M}}\left(\mathbf{q},i\Omega\right)&=\left\langle \left(n_{\uparrow}-n_{\uparrow}\right)^{2}\right\rangle \nonumber \\ 
    &=\left\langle n_{\uparrow}\right\rangle +\left\langle n_{\downarrow}\right\rangle -2\left\langle n_{\uparrow}n_{\downarrow}\right\rangle 
    \label{eq:loc_sp}
\end{align}
and
\begin{align}
   \frac{T}{N}\sum_{\mathbf{q},\Omega}\chi_{\text{ch}}\left(\mathbf{q},i\Omega\right)&=\left\langle \left(n_{\uparrow}+n_{\uparrow}\right)^{2}\right\rangle -\left\langle n_{\uparrow}+n_{\uparrow}\right\rangle ^{2}\nonumber\\
   &=\left\langle n_{\uparrow}\right\rangle +\left\langle n_{\downarrow}\right\rangle +2\left\langle n_{\uparrow}n_{\downarrow}\right\rangle -n^{2} 
   \label{eq:loc_ch}
\end{align}
where on the right-hand side of Eqs.~(\ref{eq:loc_sp}) and (\ref{eq:loc_ch}), we used the Pauli principle, i.e., $\left(c_\sigma\right)^{2}=\left(c^{\dagger}_\sigma\right)^{2}=0$, to show that  $n^{2}_{\sigma}=n_{\sigma}$. We commonly name the  above equations the local magnetic and sum rules, respectively. Adding the two sum rules, one straightforwardly obtains: 
\begin{equation}
    \frac{T}{2N}\sum_{\mathbf{q},i\Omega}\left[\chi_{\text{ch}}\left(\mathbf{q},i\Omega\right)+\chi_{\text{M}}\left(\mathbf{q},i\Omega\right)\right]=n\left(1-\frac{n}{2}\right)
    \label{eq:loc_sum_rule_sum}
\end{equation}
 where $n$ is the total local average occupation. Now, using Eqs.~\eqref{eq:chi_m_SU2} and \eqref{eq:chi_ch_SU2}, we can conveniently express Eq.~(\ref{eq:loc_sum_rule_sum}) as follows:
 \begin{equation}
     \frac{T}{2N}\sum_{\mathbf{q},i\Omega}\left[\chi_{\text{d}}\left(\mathbf{q},i\Omega\right)+\chi_{\text{m}}\left(\mathbf{q},i\Omega\right)\right]=\frac{n}{2}\left(1-\frac{n}{2}\right).
     \label{eq:loc_sum_rule_sum_final}
 \end{equation}
From Eq.~(\ref{eq:loc_sum_rule_sum_final}), we immediately notice that the sum of the local equal-time magnetic and charge susceptibilities depends only on the local electronic density. 

\subsubsection{Moriayesque $\lambda$-correction of the magnetic susceptibility}

The lattice susceptibilities computed in DMFT, Eqs.~(\ref{eq:BSE_sp}) and (\ref{eq:BSE_d}), do not fulfill the local magnetic and charge sum rules. This violation originates from the fact that, in finite dimensions, DMFT is self-consistent only at the single-particle level. The resulting lack of two-particle self-consistency causes the lattice susceptibilities to violate the sum rule in Eq.~(\ref{eq:loc_sum_rule_sum_final}) \cite{Rohringer2013, Rohringer2018}. In contrast, the impurity susceptibilities, Eq.~(\ref{eq:imp_gen_suscep}), remain consistent with the sum rule in Eq.~(\ref{eq:loc_sum_rule_sum_final}) \cite{Rohringer2013, Rohringer2018}.

Following the Moriya theory of itinerant magnetism \cite{MORIYA1991, Toschi2007}, we can impose the fulfillment of the local sum-rule, Eq.~(\ref{eq:loc_sum_rule_sum_final}), by introducing the so-called $\lambda$-correction scheme for the lattice magnetic susceptibility. This susceptibility governs the leading instability for the system considered in this work. Although the $\lambda$-correction scheme can, in principle, also be applied to the charge susceptibility \cite{Rohringer2013, Stobbe2022}, benchmarking against numerically exact quantum Monte Carlo results \cite{Schaefer2021} shows that correcting the magnetic susceptibility only provides an accurate description of spin fluctuations in the weak-coupling regime of the square-lattice Hubbard model. In practice, the $\lambda$-correction scheme consists of defining the $\lambda$-corrected magnetic lattice susceptibility as 
\begin{equation}
    \chi_{\text{m}}^{\lambda_{\text{m}},\mathbf{q}\Omega}=\left[\left(\chi_{\text{m}}^{\mathbf{q}\Omega}\right)^{-1}+\lambda_{\text{m}}\right]^{-1}
\end{equation}
and with $\lambda_{\text{m}}$ being determined such that 

\begin{equation}
    \frac{T}{2N_{\mathbf{q}}}\sum_{\mathbf{q},\Omega}\left[\chi_{\text{ch}}^{\mathbf{q}\Omega}+\chi_{\text{m}}^{\lambda_{\text{m}},\mathbf{q}\Omega}\right]\equiv\frac{n}{2}\left(1-\frac{n}{2}\right)
\end{equation}
where $\chi_{\text{m}}^{\mathbf{q}\Omega}$ is the DMFT magnetic lattice susceptibility obtained by solving Eq.~(\ref{eq:BSE_sp}). Physically speaking, the Moriayesque $\lambda$-correction corresponds to a renormalization of the DMFT magnetic correlation length; for a detailed discussion, see Refs.~\cite{Stobbe2022, malcolms2026}.

\subsection{CDMFT spin susceptibility}

\begin{figure}[t!]
  \centering
  \includegraphics[width=\linewidth]{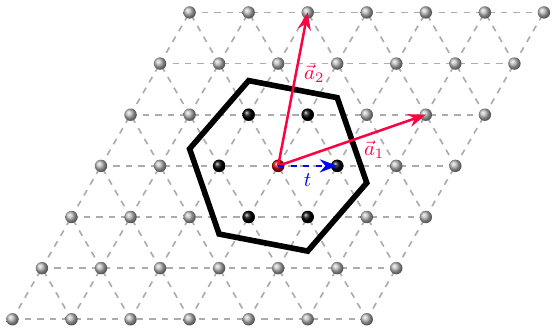}
  \caption{Supercell used in the CDMFT calculations (black solid lines) containing the first ``shell'' of nearest neighbors (black dots) around the central site (red) while retaining full $C_6$ rotational symmetry around the center.}
  \label{fig:cluster}
\end{figure}

The calculations using cellular dynamical mean-field theory (CDMFT) were carried out using a 7-site cluster, i.e., a supercell containing the first ``shell'' of nearest neighbors around the central site. Such a cluster preserves the full rotational $C_6$ symmetry around the center, cf.~Fig.~\ref{fig:cluster}.  The resulting impurity model was solved with continuous time quantum Monte Carlo in the interaction expansion~\cite{Rubtsov2005, Gull2011} (CT-INT) using the implementation in the TRIQS software package~\cite{triqs}. The interaction expansion algorithm scales more favourably with the cluster size of the impurity than the hybridization expansion and additionally avoid the sign problem much better.

Within CT-INT cluster observables are directly accessible via Monte Carlo measurements. Here we are interested in the local impurity susceptibility
\begin{equation}
  \chi^{\mathrm{loc}}(\mathbf{r},\tau;\mathbf{r}',0) = \langle S_z(\mathbf{r},\tau) S_z(\mathbf{r}',0) \rangle,
\end{equation}
where the spin operator in $z$ direction is given by
\begin{equation}
  S_z(\mathbf{r},\tau)
  = c^{\dagger}_{\up,\mathbf{r}}(\tau) c^{}_{\up,\mathbf{r}}(\tau)
  - c^{\dagger}_{\dn,\mathbf{r}}(\tau) c^{}_{\dn,\mathbf{r}}(\tau) .
\end{equation}
For Fig.~1 of the main text we extract the nearest-neighbor components $\mathbf{r} = (0,0)$ and $\mathbf{r}' = (1,0)$ of the susceptibility at equal-time $\tau = 0$.  To improve statistical significance and shrink the error bars we average this nearest-neighbor susceptibility over all six equivalent bonds $\mathbf{r}' = \{ (\pm 1,0), (\pm 1/2, \pm \sqrt{3}/2) \}$ where all $\pm$ are independent.

At $U/t = 5$ the CDMFT results are in near perfect agreement with diagrammatic Monte Carlo results owing to the very short correlation length which at this value of temperature and interaction is of the order of one lattice spacing, i.e., all correlation effects are perfectly captured by our 7-site cluster.  For the other value $U/t = 10$ we find disagreement with diagrammatic Monte Carlo at low doping $\delta \approx 0$.  This could indicate that the correlation length grows larger than the cluster and we can no longer capture all correlation effects on the local susceptibility in the 7-site cluster.

The 7-site cluster has an odd number of sites, which means that the ground state of the isolated cluster must always be spin polarized.  This means that the spin response may be overestimated and thus could be another source of the disagreement between diagrammatic Monte Carlo and CDMFT.

\section{Computational details on the diagrammatic Monte Carlo (DiagMC) calculations}
\label{sec:DiagMC}

Diagrammatic Monte Carlo (DiagMC)~\cite{Prokofev1998,Ferrero2023} computes the coefficients of the perturbative expansion of an observable in powers of the interaction $U$ by stochastically sampling the corresponding Feynman diagrams. Since the diagrams are formulated with non-interacting propagators on the infinite lattice, the results are obtained directly in the thermodynamic limit and are free of finite-size effects. In order to improve the convergence properties of the series in $U$, the expansion is performed around a non-interacting Hamiltonian corresponding to the mean-field solution of the problem. With this choice, all diagrams containing tadpole (Hartree) insertions cancel exactly, which strongly reduces the number of diagrams and the variance of the higher-order coefficients.

We compute the equal-time spin-spin correlation function $\langle S_z((0,0),0) S_z(\mathbf{r},0) \rangle$ together with the density $\langle n_\mathbf{r} \rangle$, as series $\sum_{m} a_m U^m$ at fixed $\mu$ and $T$. In the paramagnetic phase $\langle S_z(\mathbf{r},\tau) \rangle = 0$, so that the spin-spin correlation function coincides with its connected part, i.e., it is given by the sum of all connected diagrams. For each set of $m$ interaction vertices $\{(\mathbf{r}_j,\tau_j)\}_{j=1,\dots,m}$, the sum of all connected diagrams is evaluated with the connected determinant (CDet) algorithm~\cite{Rossi2017}. It first computes the sum of all (connected and disconnected) diagrams as a product of determinants of non-interacting Green functions, and then recursively subtracts the disconnected contributions. This sums a factorial number of diagrams at an exponential cost $\mathcal{O}(3^m)$, which considerably reduces the fermionic sign problem compared to the sampling of individual diagrams. The positions and imaginary times of the vertices are sampled with a many-configuration Markov chain Monte Carlo algorithm~\cite{Simkovic2021}, which samples all perturbation orders within a single Markov chain and provides their relative normalization. In this way, we obtain the series coefficients up to order $m = 10$.

Finally, the series are evaluated at the physical value of $U$ using Pad\'e approximants. The doping $\delta n = \langle n_\mathbf{r} \rangle - 1$ is obtained from the resummed density series, so that each value of $\mu$ yields one point in Fig.~1 of the main text. The error bars include both the statistical uncertainty of the coefficients and the systematic uncertainty of the resummation, which we estimate from the spread between Pad\'e approximants of different orders. The applicability of DiagMC is limited by the presence of singularities of the series close to the positive real axis in the complex $U$ plane, which make the resummation unreliable. This happens at large $U$ and close to half-filling, where the correlation length grows, and explains why DiagMC results are only available in some parameter regimes.

\FloatBarrier
\bibliography{main.bib}